\documentclass[aps,prb,twocolumn,superscriptaddress,amsmath,amssymb,floatfix]{revtex4-2}
\usepackage{graphicx}\usepackage{bm}
\usepackage[hidelinks]{hyperref}

\makeatletter
\newenvironment{wideillustration}[1]{%
  \par\onecolumngrid
  \addvspace{\intextsep}%
  \noindent\begin{minipage}{\textwidth}%
  \def\@captype{#1}%
}{%
  \end{minipage}\par
  \addvspace{\intextsep}%
  \twocolumngrid
}
\makeatother

\newcommand{\EF}{E_{F}}\newcommand{\kB}{k_{B}}\newcommand{\qTF}{q_{\rm TF}}
\newcommand{\TBG}{T_{\rm BG}}\newcommand{\dd}{\mathrm{d}}
\begin{document}
\title{In-plane and interlayer transport in superlattices with impurity, phonon, and electron-electron scattering}
\author{Yuqing Lin}
\affiliation{Condensed Matter Theory Center and Joint Quantum Institute, Department of Physics, University of Maryland, College Park, Maryland 20742, USA}
\author{Sankar Das Sarma}
\affiliation{Condensed Matter Theory Center and Joint Quantum Institute, Department of Physics, University of Maryland, College Park, Maryland 20742, USA}
\date{\today}
\begin{abstract}
We develop Boltzmann theory for the in-plane and interlayer conductivities of a periodic stack of two-dimensional electron layers with weak tunneling $t$. We consider screened charged impurities, deformation-potential and piezoelectric acoustic phonons, and electron-electron scattering.
For impurities and phonons the interlayer transport weight is $1-\cos(q_zd)$, where $q_z$ is the out-of-plane wave-vector transfer and $d$ is the period. Well below both $T_d=\hbar v_s/(k_B d)$ and the Bloch--Gr\"uneisen temperature $T_{\mathrm{BG}}$, three-dimensional screening gives conductivities proportional to $T^{-9}$ (deformation potential) and $T^{-7}$ (piezoelectric) in both directions, with $\sigma_{zz}/\sigma_{xx}\to(t/E_F)^2$. For $T_d\ll T\ll T_{\mathrm{BG}}$, the interlayer conductivities scale as $T^{-5}$ and $T^{-3}$.
Electron-electron scattering conserves in-plane momentum and gives zero in-plane resistivity in the parabolic-band model. A variational calculation with the full two-body collision operator shows that finite interlayer resistivity from these collisions requires umklapp along the stacking direction.
For $t\ll k_B T\ll E_F$, the interlayer resistivity contains collinear $T^2\ln[E_F/(k_B T)]$ contributions. With superlattice screening, the parallel and head-on logarithms are cut off at $k_B T\sim\sqrt{tE_F}$ and $k_B T\sim t$, respectively, yielding a $T^2$ law for $k_B T\ll t$.
The unscreened interlayer Coulomb collision integral diverges logarithmically at small in-plane momentum transfer.
At high temperature with fixed impurity screening, the impurity-limited conductivity decreases out of plane and increases in plane.
For illustrative GaAs parameters, the coherent model gives comparable electron-electron and charged-impurity contributions to interlayer resistivity near $6.4$ K, where the estimated linewidth is of order the hopping energy.
\end{abstract}
\maketitle

%==================================================================
\section{Introduction}
%==================================================================
Our companion Boltzmann calculation for a weakly coupled superlattice
assumed a common relaxation time $\tau(E)\propto E^p$ for in-plane and
interlayer currents~\cite{Companion}. Here we derive the relaxation rates for
impurity and acoustic-phonon scattering in a stack of two-dimensional
electron layers with period $d$ and hopping $t$~\cite{EsakiTsu1970,TsuEsaki1973,Wacker2002}.
The two transport weights sample different momentum transfers in the
layered dielectric response~\cite{DasSarmaQuinn1982}, allowing the
relaxation rates to have different temperature dependences.

We use an isolated two-dimensional electron gas (2DEG) as a baseline
for the superlattice calculation. We consider screened charged impurities and
bulk acoustic phonons coupled through the deformation-potential (DP)
and piezoelectric (PE) interactions~\cite{AndoFowlerStern1982,KawamuraDasSarma1990,KawamuraDasSarma1992}.
Foundational treatments of phonon transport in semiconductor layers
and quantum wells include those of Price~\cite{Price1981} and
Ridley~\cite{Ridley1982}. We use Pauli-blocked quasi-elastic rates to
follow the crossover from the experimentally observed
Bloch--Gr\"uneisen (BG) regime~\cite{Stormer1990} to equipartition.

For electron-electron (e-e) scattering, we use the full two-body
collision operator. These collisions conserve the in-plane current
in the parabolic band. Along the stacking direction, umklapp allows
finite dc resistivity. We calculate the head-on and parallel
contributions to that resistivity and their cutoffs at finite hopping.

Section~\ref{sec:model} introduces the model and scattering formalism,
and Secs.~\ref{sec:coulomb}--\ref{sec:eeform} derive the transport laws
for the three scattering mechanisms. Section~\ref{sec:results} presents
the numerical results and the illustrative GaAs calculation, and
Sec.~\ref{sec:discussion} discusses the implications and limitations.

%==================================================================
\section{Model and formalism}
\label{sec:model}
%==================================================================

\subsection{Isolated layer and superlattice}
We take a single isotropic 2D parabolic band, $E(\bm k)=\hbar^{2}k^{2}/(2m^{*})$, with a constant density of states per unit area $g_{0}=m^{*}/(\pi\hbar^{2})$. The density per layer, $n=g_{0}\EF$, fixes the $T=0$ Fermi energy; at finite $T$ the chemical potential of a single layer follows the exact closed form
\begin{equation}
\frac{\mu(T)}{\EF}=\vartheta\ln\left(e^{1/\vartheta}-1\right)=1+\vartheta\ln\left(1-e^{-1/\vartheta}\right),
\label{eq:mu}
\end{equation}
where $\vartheta\equiv T/\EF$ and we set $\kB=1$ unless otherwise stated. In the superlattice the layers are stacked with period $d$ along $z$ and coupled by nearest-neighbor tunneling $t$,
\begin{equation}
E(\bm k)=\frac{\hbar^{2}k_{\parallel}^{2}}{2m^{*}}+2t\left(1-\cos k_{z}d\right),\qquad m_{z}=\frac{\hbar^{2}}{2td^{2}},
\label{eq:disp}
\end{equation}
where $m_z$ is the out-of-plane effective mass at the miniband minimum. We work in the quasi-two-dimensional regime $t\ll\EF$, where the Fermi surface is an open corrugated cylinder~\cite{Companion}. At fixed layer density, the superlattice chemical potential at $T=0$ is $\EF+2t$. At finite $T$, it is given to leading order in $t$ by adding $2t$ to $\mu(T)$ from Eq.~\eqref{eq:mu}.
We define the dimensionless parameters
\begin{equation}
s=\frac{v_{s}}{v_{F}},\quad \alpha=\frac{\qTF}{k_{F}},\quad D=k_{F}d,\quad W=k_{F}w_{L}.
\label{eq:params}
\end{equation}
Here $v_s$ is the sound speed, $k_F$ and $v_F$ are the isolated-layer
Fermi wave vector and speed, and $w_L$ sets the width of the phonon
form factor (Sec.~\ref{sec:phonons}). The two-dimensional
Thomas--Fermi wave vector is $\qTF=2m^{*}e^{2}/(\kappa\hbar^{2})$,
where $\kappa$ is the background dielectric constant. In terms of
the usual two-dimensional interaction parameter
$r_s=\sqrt{2}/(k_Fa_B)$, we have $\alpha=\sqrt{2}\,r_s$, where
$a_B=\kappa\hbar^{2}/(m^{*}e^{2})$ is the effective Bohr radius.
The mass ratio is related to these by $m^{*}/m_{z}=(k_{F}d)^{2}\,t/\EF$.

\subsection{Conductivities}
In the relaxation-time approximation the sheet conductivity of an isolated layer is
\begin{equation}
\sigma^{\rm 2D}=\frac{e^{2}g_{0}}{m^{*}}\int_{0}^{\infty}\dd E\left(-\frac{\partial f}{\partial E}\right)E\,\tau_{xx}(E,T),
\label{eq:sigma2D}
\end{equation}
and the superlattice conductivities are, to leading order in $t/\EF$~\cite{Companion},
\begin{align}
\sigma_{xx}&=\frac{e^{2}g_{0}}{m^{*}d}\int_{0}^{\infty}\dd E\left(-\frac{\partial f}{\partial E}\right)E\,\tau_{xx}(E,T),
\label{eq:sxx}\\
\sigma_{zz}&=\frac{2e^{2}g_{0}t^{2}d}{\hbar^{2}}\int_{0}^{\infty}\dd E\left(-\frac{\partial f}{\partial E}\right)\tau_{zz}(E,T),
\label{eq:szz}
\end{align}
with $E$ the in-plane kinetic energy and $f$ the Fermi function evaluated using $\mu(T)$ from Eq.~\eqref{eq:mu} and $\tau_{xx}$, $\tau_{zz}$ the transport relaxation times for the two directions. We characterize the anisotropy by the reduced ratio
\begin{equation}
\mathcal A\equiv\frac{\sigma_{zz}/\sigma_{xx}}{(m^{*}/m_{z})(t/\EF)}=\frac{\EF\int\dd E\,(-\partial f/\partial E)\,\tau_{zz}}{\int\dd E\,(-\partial f/\partial E)\,E\,\tau_{xx}}.
\label{eq:A}
\end{equation}
At $T=0$, for finite relaxation times, $\mathcal A=\tau_{zz}(\EF,0)/\tau_{xx}(\EF,0)$, which gives $\mathcal A=1$ under the common-relaxation-time assumption of Ref.~\cite{Companion}.

\subsection{Transport relaxation rates in the two directions}
\label{sec:transportweights}
For scattering from $\bm k$ to $\bm k'$ with rate $W_{\bm k\bm k'}$, the linearized Boltzmann equation in the relaxation-time approximation gives, for current along direction $i$~\cite{Ziman1960,HwangDasSarma2008},
\begin{equation}
\frac{1}{\tau_{i}(\bm k)}=\sum_{\bm k'}W_{\bm k\bm k'}\,\frac{1-f(E_{\bm k'})}{1-f(E_{\bm k})}\left[1-\frac{v_{i}(\bm k')}{v_{i}(\bm k)}\right].
\label{eq:tau_general}
\end{equation}
For phonons, the scattering-in term is evaluated with
$\tau_i(\bm k')\simeq\tau_i(\bm k)$, while the occupation factors
retain the phonon energy.
For in-plane transport with quasi-elastic scattering and an isotropic in-plane dispersion, pairing opposite scattering angles gives the weight $1-\cos\theta$, where $\theta$ is the in-plane scattering angle and the in-plane momentum transfer is $q=2k\sin(\theta/2)$. For interlayer transport, $v_{z}\propto\sin k_{z}d$ and
\begin{equation}
\frac{\sin k'_{z}d}{\sin k_{z}d}=\cos(q_{z}d)+\cot(k_{z}d)\sin(q_{z}d),\qquad q_{z}=k'_{z}-k_{z}.
\label{eq:vz}
\end{equation}
With the miniband-energy change neglected, the impurity and
phonon scattering kernels are even in $q_z$. The term proportional
to $\sin(q_zd)$ therefore integrates to zero, giving
\begin{equation}
w_{zz}=1-\cos(q_{z}d),\qquad w_{xx}=1-\cos\theta=\frac{q^{2}}{2k^{2}},
\label{eq:weights}
\end{equation}
independent of $k_{z}$. Since $1-\cos(q_{z}d)$ is periodic in $q_{z}$, umklapp processes along $z$ are automatically included.
For elastic scattering uniform in $q_z$,
$\langle w_{zz}\rangle_{q_z}=1$ and $\tau_{zz}$ equals the
single-particle lifetime. The two transport times coincide for
isotropic in-plane scattering. For $|q_z|d\ll1$,
$w_{zz}\simeq(q_zd)^2/2$, so small interlayer transfers relax the
current weakly.

Equation~\eqref{eq:tau_general} treats impurities and phonons
as equilibrium scattering sources. Electron-electron scattering
couples the nonequilibrium occupations of all four states, so we
use the full two-body collision operator described in
Secs.~\ref{sec:eeformalism} and \ref{sec:eeform}.

For impurity and phonon scattering, we neglect the change in
miniband energy in energy conservation. This gives relative kinematic
corrections of order $t/\EF$ for transfers of order $k_F$. For phonons,
$T\gtrsim(t/\EF)\TBG$ estimates when the approximation is valid for
typical thermal transfers. We retain the miniband energies in the
finite-$t$ electron-electron calculation of Sec.~\ref{sec:eeform}.

\subsection{Superlattice screening}
\label{sec:screening}
For layers of negligible thickness, the Coulomb interaction in the superlattice is $v(q,q_{z})=(2\pi e^{2}/\kappa q)S(q,q_{z})$ with the structure factor [Eq.~(39) of Ref.~\onlinecite{DasSarmaQuinn1982}]
\begin{equation}
S(q,q_{z})=\frac{\sinh qd}{\cosh qd-\cos q_{z}d},
\label{eq:S}
\end{equation}
and the static Thomas--Fermi dielectric function is
\begin{equation}
\epsilon(q,q_{z})=1+\frac{\qTF}{q}\,S(q,q_{z}).
\label{eq:eps}
\end{equation}
This is the static Thomas--Fermi limit of the response in Ref.~\onlinecite{DasSarmaQuinn1982}. In this dielectric function we neglect finite-layer-thickness and interlayer-tunneling corrections to the response of electrostatically coupled layers.
For $qd\gg1$, $S\to1$ and screening is that of an isolated layer, $\epsilon\to1+\qTF/q$. For $qd\ll1$ and $q_{z}d\ll1$, $S\simeq2q/[d(q^{2}+q_{z}^{2})]$ and
\begin{equation}
\epsilon\simeq1+\frac{\kappa_{3}^{2}}{Q^{2}},\qquad \kappa_{3}^{2}=\frac{2\qTF}{d},\qquad Q^{2}=q^{2}+q_{z}^{2}.
\label{eq:eps3D}
\end{equation}
This is the three-dimensional Thomas--Fermi form. At fixed
$q_z$ away from a reciprocal-lattice vector,
$\epsilon\to1+\qTF d/[1-\cos(q_zd)]$ as $q\to0$.
We use fixed $\qTF$ for the phonon calculations and as the baseline for charged impurities. Appendix~\ref{app:thermal_impurity} examines thermal screening in the long-wavelength limit, and Sec.~\ref{sec:gaas} compares fixed and finite-$q$ screening for GaAs impurities. The superlattice-screened e-e calculation uses the finite-temperature Lindhard polarizability (Sec.~\ref{sec:eeformalism}).

\subsection{Electron-electron interaction and collision integral}
\label{sec:eeformalism}
For electron-electron (e-e) scattering with superlattice screening,
we use the same layered dielectric form as for impurities and phonons.
We write $\eta\equiv k_{z}d\in(-\pi,\pi]$ for the reduced interlayer momentum, $w(\eta)=2t(1-\cos\eta)$ for the miniband energy of Eq.~\eqref{eq:disp}, so that $v_{z}=(2td/\hbar)\sin\eta$, and in the e-e formulas we set $\hbar=\kB=1$ except where restored explicitly.

For Bloch states $|\bm k_{\parallel},k_{z}\rangle$ of the tight-binding superlattice (Wannier functions localized on the layers, interlayer overlap neglected in the interaction), the direct matrix element for the transfer $(\bm q,q_{z})$ is $\langle3,4|U|1,2\rangle=(d/\mathcal V)\,V(q,\phi)$, where $\mathcal V$ is the sample volume, $\phi=q_zd$, and $V(q,\phi)=(2\pi e^{2}/\kappa q)S(q,\phi)/\epsilon(q,\phi)$ is the screened layered interaction, with the structure factor \eqref{eq:S} and the superlattice dielectric function \eqref{eq:eps}. The impurity matrix element uses the screened Coulomb form [Eq.~\eqref{eq:VSL}]. The dielectric function also screens the phonon couplings (Sec.~\ref{sec:phonons}). Lattice translation symmetry conserves total interlayer crystal
momentum modulo $G=2\pi/d$. The direct matrix element depends on the
reduced transfer and applies to both normal and umklapp collisions. The bare interaction $(2\pi e^{2}/\kappa q)S$ has two limits that fix its interpretation: for $qd\gg1$ it becomes $2\pi e^{2}/\kappa q$ independent of $\phi$, i.e., purely intralayer and local in the layer index; for $qd\ll1$ and $\phi\ll1$ it becomes $4\pi e^{2}/[\kappa d(q^{2}+q_{z}^{2})]$, the 3D Coulomb interaction of a medium of average density $n/d$. The second limit is responsible for the infrared singularity of the unscreened problem (Sec.~\ref{sec:eebare}) and is removed by the superlattice screening of Eq.~\eqref{eq:eps3D}.

Three forms of the interaction are considered below: (a) the unscreened (bare) layered interaction, $\epsilon=1$; (b) \emph{layer screening}, $\epsilon=1+\qTF/q$, in which each layer screens only the intralayer $1/q$ factor, so that $V=(2\pi e^{2}/\kappa)S/(q+\qTF)$; and (c) the \emph{superlattice screening} of Eq.~\eqref{eq:eps}, $V=(2\pi e^{2}/\kappa)S/(q+\qTF S)$, which uses the static dielectric function of the layered electron gas~\cite{DasSarmaQuinn1982} with the full $q_{z}$ dependence.
We use form (c) for superlattice screening of impurities and
phonons. Form (b) gives simpler analytic limits and provides a
reference with a $q_z$-independent dielectric function.

In the superlattice-screened e-e calculation, we replace $\qTF$ by
$\qTF\,\Pi(q,T)/g_0$, where $\Pi$ is the static polarizability of an
isolated layer at the same density. We use the Maldague form~\cite{Maldague1978} at
finite $T$. At $T=0$, $\Pi(q,0)/g_0=1$ for $q\le2k_F$ and
$1-\sqrt{1-4k_F^2/q^2}$ for $q>2k_F$.

For incoming state 1 of spin $\sigma_1$, summing over the spin
of partner 2 and over the ordered final states gives the kernel
\begin{equation*}
|M|^2=\left(\frac{d}{\mathcal V}\right)^2
\big[V^2+V'^2-VV'\big],
\end{equation*}
where $V=V(q,\phi)$ and $V'=V(q',\phi')$.
The direct transfer $1\to3$ is $(\bm q,\phi)$. The exchange transfer
$1\to4$ is $(\bm q',\phi')$, with $\bm q'=\bm k_4-\bm k_1$ and
$\phi'=\eta_4-\eta_1$. The opposite-spin contribution is $V^2$
and the same-spin contribution is $(V-V')^2/2$ for ordered final
pairs. Symmetrizing under $3\leftrightarrow4$ gives the kernel
above. Under the ordered final-state sum, this kernel is equivalent
to $(d/\mathcal V)^2(2V^2-VV')$.
Summing over the incoming spin supplies a factor
of two in both the driving vector and the collision quadratic form.

\emph{Linearized collision integral and variational principle.} Writing $f_{\bm k}=f(E_{\bm k})+(-\partial f/\partial E)\Phi_{\bm k}$, the linearized Boltzmann equation in a uniform electric field $\bm{\mathcal E}$ is $-e\,\bm{\mathcal E}\cdot\bm v_{\bm k}(-\partial f/\partial E)=(P\Phi)_{\bm k}$, with the symmetric, positive semidefinite collision operator
\begin{equation}
\langle\Phi,P\Phi\rangle=\frac{1}{4T}\sum_{1234}W_{12\to34}\,f_{1}f_{2}(1-f_{3})(1-f_{4})\,(\Delta\Phi)^{2},
\label{eq:PPhi}
\end{equation}
where $\Delta\Phi\equiv\Phi_{1}+\Phi_{2}-\Phi_{3}-\Phi_{4}$, $W_{12\to34}=(2\pi/\hbar)|M|^{2}\delta(E_{1}+E_{2}-E_{3}-E_{4})$, the sum runs over all states with in-plane momentum conservation $\bm k_{1}+\bm k_{2}=\bm k_{3}+\bm k_{4}$ and $\eta_{1}+\eta_{2}=\eta_{3}+\eta_{4}\pmod{2\pi}$, and $\langle\Phi,\Psi\rangle=\sum_{\bm k}\Phi_{\bm k}\Psi_{\bm k}$. The conductivity along $z$ is the maximum over all $\Phi$ of the variational functional~\cite{Ziman1960}
\begin{equation}
\sigma_{zz}[\Phi]=\frac{e^{2}}{\mathcal V}\,\frac{\langle\Phi,X\rangle^{2}}{\langle\Phi,P\Phi\rangle},\qquad X_{\bm k}\equiv v_{z}(\bm k)\left(-\frac{\partial f}{\partial E}\right),
\label{eq:var}
\end{equation}
the maximum being the exact Boltzmann conductivity; any trial $\Phi$ gives a lower bound on $\sigma_{zz}$, i.e., an upper bound on $\rho_{zz}$.

%==================================================================
\section{Screened Coulomb impurity scattering}
\label{sec:coulomb}
%==================================================================

\subsection{Isolated layer}
For charged impurities in the 2DEG plane, fixed
Thomas--Fermi screening gives $V(q)=2\pi e^{2}/[\kappa(q+\qTF)]$,
the 2D analog of Brooks--Herring screening~\cite{Brooks1955}.
With $x\equiv E/\EF$ and $\alpha=\qTF/k_F$, the transport rate is
\begin{equation}
\frac{1}{\tau_{C}(x)}=\frac{1}{\tau'}\int_{0}^{\pi}\dd\theta\,\frac{2\sin^{2}(\theta/2)}{\left[2\sqrt{x}\sin(\theta/2)+\alpha\right]^{2}},
\label{eq:tauC}
\end{equation}
with $1/\tau'=n_{i}m^{*}(2\pi e^{2}/\kappa)^{2}/(\pi\hbar^{3}k_{F}^{2})$
and $n_i$ the impurity density per unit area. For $x\ll\alpha^2$,
the potential is effectively short range and the rate approaches the
energy-independent value $\pi/(\tau'\alpha^2)$. At fixed screening,
Eq.~\eqref{eq:sigma2D} gives $\sigma_C^0=ne^2\tau_C(\EF)/m^{*}$
as $T\to0$.
For $x\gg\alpha^2$, typical momentum transfers exceed $\qTF$ and
the transport rate approaches the Rutherford limit. With $k$ in units
of $k_F$, the leading screening correction is
\begin{equation}
\frac{1}{\tau_{C,xx}(k)}\simeq\frac{1}{\tau'}\,\frac{\pi}{2k^{2}}\left[1-\frac{2\alpha}{\pi k}\left(\ln\frac{4k}{\alpha}-\frac12\right)+O\!\left(\frac{\alpha^{2}}{k^{2}}\right)\right].
\label{eq:Ruth}
\end{equation}
Thus $\tau_C\propto E$. In the nondegenerate regime with
$T\gg\max(1,\alpha^2)\EF$, Eq.~\eqref{eq:sigma2D} gives
\begin{equation}
{\sigma_{C,xx}(T)\sim}\sigma_{C}^{0\prime}\,\frac{4}{\pi}\frac{T}{\EF},
\label{eq:sCinf}
\end{equation}
with $\sigma_{C}^{0\prime}\equiv ne^{2}\tau'/m^{*}$.
For strong screening, $T^{*}\equiv\alpha^{2}\EF$ sets the
crossover scale. The logarithmic correction in Eq.~\eqref{eq:Ruth}
slows the approach to the linear law. At $T=100\,\EF$ and $\alpha=4$,
the local conductivity exponent is about $0.82$.

\subsection{Superlattice: closed-form average over interlayer momentum}
For an impurity in one of the layers, the screened Fourier
component is
\begin{equation}
V(q,\phi)=\frac{2\pi e^{2}}{\kappa}\,\frac{S(q,\phi)}{q+\qTF S(q,\phi)},\qquad \phi=(k'_{z}-k_{z})d,
\label{eq:VSL}
\end{equation}
and the rates are
\begin{align}
\frac{1}{\tau_{C,i}(k)}&=\frac{n_{i}m^{*}}{\pi\hbar^{3}}\left(\frac{2\pi e^{2}}{\kappa}\right)^{2}\nonumber\\
&\quad\times\int_{0}^{\pi}\dd\theta\int_{-\pi}^{\pi}\frac{\dd\phi}{2\pi}\left[\frac{S}{q+\qTF S}\right]^{2}w_{i},
\label{eq:tauSL}
\end{align}
with $w_{xx}=1-\cos\theta$ and $w_{zz}=1-\cos\phi$. Writing $a=qd$ and $C=\cosh a+(\qTF/q)\sinh a$, so that $S/(q+\qTF S)=(\sinh a/q)/(C-\cos\phi)$, the exact $\phi$ averages are
\begin{align}
\Big\langle\Big[\frac{S}{q+\qTF S}\Big]^{2}\Big\rangle_{\phi}&=\frac{\sinh^{2}a}{q^{2}}\,\frac{C}{(C^{2}-1)^{3/2}},
\label{eq:phixx}\\
\Big\langle\Big[\frac{S}{q+\qTF S}\Big]^{2}(1-\cos\phi)\Big\rangle_{\phi}&=\frac{\sinh^{2}a}{q^{2}}\,\frac{1}{(C+1)\sqrt{C^{2}-1}}.
\label{eq:phizz}
\end{align}
These follow by differentiating $\langle(C-\cos\phi)^{-1}\rangle_\phi=(C^2-1)^{-1/2}$ and reduce both rates to single integrals over $\theta$. For $qd\gg1$ both expressions tend to $1/(q+\qTF)^{2}$, the isolated-layer result. In the unscreened limit $\qTF\to0$ they become
\begin{equation}
\frac{\coth(qd)}{q^{2}}\quad\text{and}\quad\frac{\tanh(qd/2)}{q^{2}},
\label{eq:unscr}
\end{equation}
respectively.
At small $q$, the first behaves as $1/(dq^3)$ and the second as
$d/(2q)$. The in-plane weight $q^2/(2k^2)$ reduces the first
singularity to $1/q$. Since $q\simeq k\theta$ at small angles, both
unscreened rates diverge logarithmically in the infinite superlattice.

\subsection{Limits and asymptotics}
\emph{Short-range limit.}
For Fermi-surface scattering, $\alpha\gg1$ and $\qTF d\gg1$
ensure $q\ll\qTF S$ at all scattering angles. The matrix element
then becomes angle independent and $\tau_{xx}=\tau_{zz}$, as assumed
in Ref.~\cite{Companion} for short-range scatterers.
For $\alpha=4$ and $k_{F}d=1$, $2$, $10$ we find
$\mathcal A(T=0)=\tau_{zz}(\EF)/\tau_{xx}(\EF)=1.04$, $0.90$, $0.83$.

\emph{High-energy limit.}
For $k\gg\max(\alpha,D^{-1})$ in units of $k_F$, the in-plane
rate has the same leading Rutherford term and logarithmic correction
as Eq.~\eqref{eq:Ruth}. The nonlogarithmic correction depends on
$D$. The interlayer rate is dominated by small angles. Changing
variables from $\theta$ to $q$ gives
\begin{equation}
{\frac{1}{\tau_{C,zz}(k)}\sim\frac{c_{zz}}{\tau' k},
\qquad c_{zz}=k_F\int_0^\infty\dd q\,F_{zz}(q),}
\label{eq:tauzzC}
\end{equation}
where $F_{zz}(q)$ is the average in Eq.~\eqref{eq:phizz} and
$q$ is in physical units. For $\qTF d\gg1$, $c_{zz}\simeq1/\alpha$.
At $\alpha=4$ we obtain $c_{zz}=0.2251$, $0.2407$, $0.2494$ for
$k_{F}d=1$, $2$, $10$, respectively.
With screening held fixed, Eqs.~\eqref{eq:Ruth} and \eqref{eq:tauzzC} give $\tau_{xx}\propto E$ and $\tau_{zz}\propto E^{1/2}$. The analogy with the isolated-layer quantum lifetime concerns the absence of the in-plane transport factor $1-\cos\theta$ from the small-angle contribution; the distinction between quantum and transport lifetimes is discussed in Ref.~\onlinecite{DasSarmaStern1985}.

Define $\sigma_{C,zz}^{0\prime}\equiv2e^{2}g_{0}t^{2}d\tau'/\hbar^{2}$.
For fixed screening and $T\gg\max(1,\alpha^2,D^{-2})\EF$,
Eqs.~\eqref{eq:sxx} and \eqref{eq:szz} give
\begin{align}
{\frac{\sigma_{C,zz}(T)}{\sigma_{C,zz}^{0\prime}}}&{\sim}\frac{\sqrt\pi}{2c_{zz}}\left(\frac{\EF}{T}\right)^{1/2},\nonumber\\
\mathcal A&{\sim}\frac{\pi^{3/2}}{8c_{zz}}\left(\frac{\EF}{T}\right)^{3/2}.
\label{eq:Chigh}
\end{align}
The interlayer conductivity decreases as $T^{-1/2}$ while the
in-plane conductivity grows linearly. The logarithmic correction in
Eq.~\eqref{eq:Ruth} slows the approach to the anisotropy power law.

%==================================================================
\section{Acoustic-phonon scattering}
\label{sec:phonons}
%==================================================================

\subsection{Pauli-blocked quasi-elastic rates}
The electrons couple to bulk (three-dimensional) acoustic phonons of wave vector $\bm Q=(\bm q,q_{z})$ and energy $\hbar\omega_{Q}=\hbar v_{s}Q$. To account for the finite spread of the electrons in the phonon coupling, we use the Fang--Howard form factor~\cite{FangHoward1966}, $|F(q_{z})|^{2}=[1+(q_{z}w_{L})^{2}]^{-3}$. This shape follows from the normalized single-interface envelope $\xi(z)=\sqrt{b^3/2}\,z e^{-bz/2}$ for $z\ge0$, with $w_L=b^{-1}$~\cite{KawamuraDasSarma1992}. The matrix elements are
\begin{equation}
|M_{\rm DP}(Q)|^{2}=\frac{\Xi^{2}\hbar Q}{2\rho v_{s}},\qquad |M_{\rm PE}(Q)|^{2}=\frac{(eh_{14})^{2}\hbar\,\bar A}{2\rho v_{s}\kappa^{2}Q},
\label{eq:M}
\end{equation}
with $\Xi$ the deformation potential, $\rho$ the mass density, $h_{14}$ the piezoelectric constant, and $\bar A$ an angular average (isotropic approximation, single sound velocity). Both couplings are screened by $\epsilon(q,q_{z})$ of Eq.~\eqref{eq:eps}. Keeping the electron occupation factors required by the linearized quantum Boltzmann equation~\cite{HwangDasSarma2008}, the rates are
\begin{align}
\frac{1}{\tau_{i}(E,T)}&=\frac{m^{*}}{\pi^{2}\hbar^{3}}\int_{0}^{\pi}\dd\theta\int_{0}^{\infty}\dd q_{z}\,|F(q_{z})|^{2}\nonumber\\
&\quad\times\frac{|M(Q)|^{2}}{\epsilon(q,q_{z})^{2}}\,w_{i}\,P(E,\hbar\omega_{Q}),
\label{eq:tauph}\\
P(E,\hbar\omega)&=N_{\omega}\frac{1-f(E+\hbar\omega)}{1-f(E)}\nonumber\\
&\quad+(N_{\omega}+1)\frac{1-f(E-\hbar\omega)}{1-f(E)},
\label{eq:P}
\end{align}
where $N_{\omega}=[e^{\hbar\omega/T}-1]^{-1}$ and the second (emission) term is present only for $E>\hbar\omega$. 
For $\hbar\omega\ll T$ with both processes allowed,
$P\simeq2T/\hbar\omega$. At $E=\mu>\hbar\omega$,
\begin{equation}
P(\mu,\hbar\omega)=\frac{2}{\sinh(\hbar\omega/T)}.
\label{eq:Pmu}
\end{equation}
Pauli blocking suppresses the contribution of phonons with
$\hbar\omega\gg T$ at the Fermi surface. We use
Eqs.~\eqref{eq:tauph} and \eqref{eq:P} in the relaxation-time
approximation, with quasi-elastic in-plane momentum transfer, to
calculate the temperature crossovers.

\subsection{Temperature scales and scaling laws}
\label{sec:counting}
Using $\hbar\omega_{Q}=2s\EF(Q/k_{F})$, we define
\begin{align}
\TBG&=4s\EF,\qquad T_{d}=\frac{\hbar v_{s}}{d}=\frac{2s\EF}{k_{F}d},\nonumber\\
T_{w}&=\frac{\hbar v_{s}}{w_{L}}=\frac{2s\EF}{k_{F}w_{L}}.
\label{eq:scales}
\end{align}
These scales correspond to the thermal phonon wave vector
$q_T=T/(\hbar v_s)$ reaching $2k_F$, $1/d$, and $1/w_L$, respectively.
The degeneracy scale is $\EF$. For our parameters
($s=0.1$, $k_{F}w_{L}=0.2$), $\TBG=0.4\,\EF$, $T_{w}=\EF$,
and $T_{d}=0.2\,\EF$, $0.1\,\EF$, $0.02\,\EF$ for
$k_{F}d=1$, $2$, $10$.

For bulk phonons at $T\ll\min(\TBG,T_w)$, the thermal
$q$ and $q_z$ integrations supply $T^2$, as does the in-plane
transport weight. The squared DP and PE matrix elements scale as
$T$ and $T^{-1}$, giving unscreened rates proportional to $T^5$
and $T^3$. Strong isolated-layer screening adds two powers through
$\epsilon^{-2}\simeq q^2/\qTF^2$ ($q_T\ll\qTF$). In the superlattice
at $T\ll T_d$, three-dimensional screening adds four powers through
$\epsilon^{-2}\simeq d^2Q^4/(4\qTF^2)$ ($q_T\ll\kappa_3$).
In that regime the interlayer weight is also quadratic in the
thermal momentum, so both directions have the same exponents.
These BG powers describe momentum relaxation, whereas energy-loss
rates weight scattering by the transferred phonon energy~\cite{KawamuraDasSarmaJalabertJain1990}.

\subsection{Bloch--Gr\"uneisen regime: isolated layer}
For $T\ll\TBG$ only small-$Q$ phonons contribute, $F\simeq1$, $\epsilon\simeq\qTF/q$, and $w_{xx}\simeq q^{2}/2k_{F}^{2}$. Using Eq.~\eqref{eq:Pmu} and polar coordinates $(q,q_{z})=Q(\cos\psi,\sin\psi)$, the rate at the Fermi energy is
\begin{equation}
\frac{1}{\tau_{xx}(\EF)}=\mathcal C_{\lambda}\,\frac{3\pi}{16}\,\frac{I_{m}}{k_{F}^{3}\qTF^{2}}\left(\frac{T}{\hbar v_{s}}\right)^{m+1},
\label{eq:BG2D}
\end{equation}
with $m=6$ (DP) and $m=4$ (PE).
Writing $|M|^2=\mathcal C'_\lambda Q^{\pm1}$ in Eq.~\eqref{eq:M},
we define $\mathcal C_\lambda=m^*\mathcal C'_\lambda/(\pi^2\hbar^3)$.
The thermal integral is
\begin{equation}
I_{m}\equiv\int_{0}^{\infty}\frac{x^{m}\,\dd x}{\sinh x}=2\left(1-2^{-(m+1)}\right)m!\,\zeta(m+1).
\label{eq:Im}
\end{equation}
This gives the screened laws $1/\tau\propto T^{7}$ (DP) and $T^{5}$ (PE) for bulk phonons scattering 2D electrons, consistent with Kawamura and Das Sarma~\cite{KawamuraDasSarma1992}. The energy-local relaxation-time approximation (RTA) averages $\tau(E)$ over the thermal window, in which $P$ and $\tau$ vary on the scale $T$:
\begin{equation}
\sigma^{\rm 2D}=\frac{e^{2}g_{0}}{m^{*}}\,\EF\,c_{m}\,\tau_{xx}(\EF){\qquad\text{(RTA)}},
\label{eq:cm}
\end{equation}
where $c_m$ is the thermal averaging factor (Appendix~\ref{app:BG}).

In the deep BG regime, projecting the inelastic collision operator
onto the current harmonic with an energy-independent amplitude
(Appendix~\ref{app:BG}) replaces $c_m$ in Eq.~\eqref{eq:cm} with
\begin{equation}
\frac{I_m}{J_m},\qquad J_m=(m+1)!\,\zeta(m+1).
\label{eq:bgJ}
\end{equation}
Thus the leading inelastic conductivities in the same quasi-elastic momentum approximation are
\begin{equation}
\sigma_{\rm DP}\propto{\frac{1}{J_6}}\left(\frac{\TBG}{T}\right)^{7},\quad \sigma_{\rm PE}\propto{\frac{1}{J_4}}\left(\frac{\TBG}{T}\right)^{5},
\label{eq:sBG2D}
\end{equation}
for $T\ll\TBG$.

\subsection{Bloch--Gr\"uneisen regime: superlattice}
\label{sec:BGSL}
In the superlattice two BG regimes exist, depending on the ratio of the thermal phonon wave vector to $1/d$.

\emph{Three-dimensional screening regime, $T\ll T_{d}$ (and $T\ll\TBG$).}
For $Qd\ll1$, the quadratic weights are
$w_{xx}=Q^{2}\cos^{2}\psi/(2k_{F}^{2})$ and
$w_{zz}=d^{2}Q^{2}\sin^{2}\psi/2$. With three-dimensional screening,
angular integration gives
\begin{align}
\frac{1}{\tau_{xx}(\EF)}&=\mathcal C_{\lambda}\,\frac{\pi d^{2}}{16}\,\frac{I_{m}}{k_{F}^{3}\qTF^{2}}\left(\frac{T}{\hbar v_{s}}\right)^{m+1},
\label{eq:BG3D}\\
\frac{1}{\tau_{zz}(\EF)}&=(k_{F}d)^{2}\,\frac{1}{\tau_{xx}(\EF)},
\label{eq:BG3Dzz}
\end{align}
with $m=8$ (DP) and $m=6$ (PE), yielding conductivity powers $T^{-9}$
and $T^{-7}$ in both directions. The inelastic factor $I_m/J_m$
multiplies the Fermi-energy Drude conductivity in each direction.
The conductivity correction is common to both directions. It therefore cancels in the anisotropy, which
is set by the ratio of the two angularly averaged weights.
\begin{equation}
\mathcal A\to\frac{1}{(k_{F}d)^{2}},\qquad\frac{\sigma_{zz}}{\sigma_{xx}}\to\frac{m^{*}}{m_{z}}\frac{t}{\EF}\frac{1}{(k_{F}d)^{2}}=\left(\frac{t}{\EF}\right)^{2}.
\label{eq:Auniv}
\end{equation}
\emph{Two-dimensional screening window, $T_{d}\ll T\ll\TBG$.}
Under the BG conditions above, typical in-plane transfers
satisfy $qd\gg1$ and screening approaches the isolated-layer form.
The in-plane conductivity follows Eq.~\eqref{eq:sBG2D}. The
interlayer weight averages to unity over the thermal $q_z$ range,
giving
\begin{equation}
\frac{1}{\tau_{zz}(\EF)}=\mathcal C_{\lambda}\,\frac{\pi}{2}\,\frac{I_{m}}{k_{F}\qTF^{2}}\left(\frac{T}{\hbar v_{s}}\right)^{m+1},
\label{eq:BGwin}
\end{equation}
with $m=4$ (DP) and $m=2$ (PE). The screened interlayer
conductivities scale as $T^{-5}$ and $T^{-3}$, respectively, two
powers weaker than in the plane.

Without screening, the interlayer DP conductivity scales as
$T^{-3}$. For unscreened PE scattering, the range
$1/d\ll Q\ll q_T$ has $P\simeq2T/(\hbar v_s Q)$ and an interlayer
weight of order unity. The measure $Q\,\dd Q$ and
$|M_{\rm PE}|^2\propto Q^{-1}$ then give a rate proportional to
$T\int_{1/d}^{q_T}\dd Q/Q$, so
$\sigma_{zz}^{\rm PE}\propto[T\ln(T/T_d)]^{-1}$ to leading
logarithmic accuracy. The weight $1-\cos(q_zd)$ cuts off the
logarithm below $Q\sim1/d$.

For bulk phonons in the window $T_d\ll T\ll\TBG$, the RTA
anisotropy used for the numerical curves is
\begin{equation}
\mathcal A\simeq\frac{3}{2}\,\frac{c_{m-2}}{c_{m}}\,\frac{I_{m}}{I_{m-2}}\left(\frac{T}{\TBG}\right)^{2},
\label{eq:Awin}
\end{equation}
with $m=6$ (DP) or $4$ (PE), until it saturates near $\TBG$.

\subsection{Beyond the Bloch--Gr\"uneisen regime}
In equipartition, $P\simeq2T/\hbar\omega_Q$ and the rates become
\begin{equation}
\frac{1}{\tau_{i}}\simeq\mathcal C_{\lambda}\,\frac{2T}{\hbar v_{s}}\int_{0}^{\pi}\dd\theta\int_{0}^{\infty}\dd q_{z}|F|^{2}\,\frac{Q^{\pm1}}{Q}\,\frac{w_{i}}{\epsilon^{2}}.
\label{eq:EP}
\end{equation}
In a degenerate gas, $T\gg\TBG,T_w$ suffices for this limit.
For unscreened DP scattering, $\int_{0}^{\infty}|F|^{2}\dd q_{z}=3\pi/16w_{L}$ and $\int_{0}^{\infty}|F|^{2}\cos(q_{z}d)\,\dd q_{z}=(\pi/16w_{L})e^{-d/w_{L}}[3+3d/w_{L}+(d/w_{L})^{2}]$, so that $\tau_{\rm DP}$ is energy independent ($p=0$) in both directions and
\begin{equation}
\frac{\tau_{zz}}{\tau_{xx}}=\left[1-e^{-d/w_{L}}\left(1+\frac{d}{w_{L}}+\frac{d^{2}}{3w_{L}^{2}}\right)\right]^{-1}\simeq1\,{(d\gg w_L)},
\label{eq:EPDP}
\end{equation}
because $\int_{0}^{\pi}(1-\cos\theta)\,\dd\theta=\int_{0}^{\pi}\dd\theta=\pi$.
Thus $\sigma_{xx},\sigma_{zz}\propto1/T$ in degenerate equipartition.
For $\TBG\ll T\ll T_w$, the thermal cutoff $q_z\sim q_T$
instead gives an unscreened DP rate proportional to $T^2$ in the
plane. The interlayer rate has the same power for $T\gg T_d$;
for $T\ll T_d$ its quadratic transfer weight gives a $T^4$ rate.

In unscreened PE equipartition, the in-plane lifetime scales
as $E^{1/2}/T$ for $kw_L\ll1$, since
$\int_0^\infty\dd q_z\,|F|^2/Q^2\simeq\pi/(2q)$ at $qw_L\ll1$.
For $kw_L\gg1$ the in-plane lifetime scales as $E/T$,
while the interlayer lifetime scales as $E^{1/2}/T$ owing to
small-angle scattering. In the 2D-screened range $q\ll\qTF$,
the in-plane screening factor $q^2/\qTF^2$ lowers the lifetime
energy exponent by one for each coupling.

To obtain the nondegenerate conductivities, write
$\tau_i(E,T)=\tau_i(\EF,T)(E/\EF)^{p_i}$. Equations~\eqref{eq:sxx}
and \eqref{eq:szz} then give
$\sigma_{xx}\propto\Gamma(p_{xx}+2)(T/\EF)^{p_{xx}}\tau_{xx}(\EF,T)$
and
$\sigma_{zz}\propto\Gamma(p_{zz}+1)(T/\EF)^{p_{zz}-1}\tau_{zz}(\EF,T)$
for a power law over the thermal window, with $p_{xx}>-2$ and
$p_{zz}>-1$, respectively~\cite{Companion}. Otherwise the low-energy
cutoff must be retained. The
scales $\alpha^2\EF$, $\EF/(k_Fw_L)^2$, and $T_w$ can be comparable,
so the calculated exponents vary through the crossover
(Fig.~\ref{fig:exponents}).

%==================================================================
\section{Electron-electron scattering}
\label{sec:eeform}
%==================================================================
The open Fermi surface permits interlayer umklapp without thermal
activation. We use the collision operator of Sec.~\ref{sec:eeformalism}
to calculate the interlayer resistivity.

\subsection{Zero modes: what e-e scattering can and cannot relax}
\label{sec:eezero}
For spin-independent disturbances, the collision invariants
include $\Phi=1$, $\Phi=E_{\bm k}$, and $\Phi=\bm k_\parallel$.
The in-plane drive has a nonzero projection onto the momentum
zero mode. The in-plane Boltzmann equation therefore has no
steady-state solution and the e-e conductivity diverges:
\begin{equation}
\rho_{xx}^{\rm ee}=\rho_{yy}^{\rm ee}=0\qquad\text{exactly, for all $T$, $t$, and $V$.}
\label{eq:rhoxx0}
\end{equation}
In this model, e-e scattering can affect $\rho_{xx}$ through
its interplay with momentum-relaxing scattering.

If all collisions were normal, $\eta_1+\eta_2=\eta_3+\eta_4$
would hold as an equality of momenta in the chosen zone and
$\Phi=\eta$ would also be a zero mode. Since
$\langle\eta,X_z\rangle$ is nonzero, the interlayer current would
have a nondecaying component and $\rho_{zz}^{\rm ee}$ would
vanish~\cite{Ziman1960,Mazur,*Suzuki1971}. Thus finite
interlayer dc resistivity requires umklapp. Normal collisions can
also relax the current once umklapp removes the momentum zero mode.
The numerical umklapp contribution remains of order one at low
temperature (Fig.~\ref{fig:eeumk}).

\subsection{Variational formulation and flat-miniband reduction}
\label{sec:eeexact}
We express the e-e interlayer resistivity as a rate $\Gamma_{zz}^{\rm ee}$ through
\begin{equation}
\rho_{zz}^{\rm ee}\equiv\frac{\Gamma_{zz}^{\rm ee}}{\sigma_{0}},\qquad\sigma_{0}\equiv\frac{2e^{2}g_{0}t^{2}d}{\hbar^{2}},
\label{eq:tauzzee}
\end{equation}
where $\sigma_0\tau$ is the degenerate relaxation-time conductivity
of Eq.~\eqref{eq:szz} for a constant $\tau$. The thermal integrals
are already included in $\Gamma_{zz}^{\rm ee}$. In the
nondegenerate regime the Drude prefactor falls to $\sigma_0\EF/T$,
so the effective current-relaxation rate is
$(\EF/T)\Gamma_{zz}^{\rm ee}$. The quasiparticle inverse
lifetime is calculated separately (Appendix~\ref{app:mc}).

Converting the sums in Eq.~\eqref{eq:PPhi} to integrals,
$\sum_{\bm k}\to\mathcal Vd^{-1}\int\dd^2k/(2\pi)^2
\langle\cdots\rangle_\eta$ per spin, with
$\langle\cdots\rangle_\eta=\int_{-\pi}^\pi\dd\eta/(2\pi)$,
the variational estimate for a trial function $\Phi$ is
\begin{equation}
\Gamma_{zz}^{\rm ee}=\frac{2\pi g_{0}t^{2}\,I[\Phi]}{T\,\mathcal N[\Phi]^{2}}\qquad(\hbar=1),
\label{eq:invtau}
\end{equation}
with
\begin{equation*}
\mathcal N[\Phi]\equiv\frac{\langle\Phi,X\rangle}{\mathcal V}
=2t\cdot2\int\frac{\dd^2 k}{(2\pi)^2}
\left\langle-\frac{\partial f}{\partial E}\sin\eta\,\Phi\right\rangle_{\eta}.
\end{equation*}
The second factor of $2$ accounts for spin. The collision integral is
\begin{align}
I[\Phi]=\int\frac{\dd^{2}k_{1}\dd^{2}k_{2}\dd^{2}q}{(2\pi)^{6}}\Big\langle&\delta(E_{1}+E_{2}-E_{3}-E_{4})\nonumber\\
&\times f_{1}f_{2}(1-f_{3})(1-f_{4})\nonumber\\
&\times\left[2V^{2}-VV'\right](\Delta\Phi)^{2}\Big\rangle_{\eta_{1}\eta_{2}\phi},
\label{eq:I}
\end{align}
where $\bm k_3=\bm k_1+\bm q$, $\bm k_4=\bm k_2-\bm q$,
$\eta_3=\eta_1+\phi$, and $\eta_4=\eta_2-\phi$ (reduced to the zone),
with $V=V(q,\phi)$ and $V'=V(q',\phi')$.
The integrand uses the equivalent ordered-sum kernel of
Sec.~\ref{sec:eeformalism}. For several basis functions $\Phi_m$,
$\sigma_{zz}=e^2\mathcal N^{\rm T}D^{-1}\mathcal N$ with
$D_{mn}=\langle\Phi_m,P\Phi_n\rangle/\mathcal V$ and
$\mathcal N_m=\mathcal N[\Phi_m]$.

In the flat-miniband approximation, the occupations and
energy conservation are independent of $\eta$. The interaction
depends on $\eta$ only through reduced transfers, so the collision
operator commutes with a common shift of all $\eta$ and acts
separately on each harmonic $e^{in\eta}$. The drive is proportional
to $\sin\eta$, and reflection symmetry preserves its odd parity.
The exact solution therefore has the form
\begin{equation}
\Phi(\eta,\varepsilon)=\sin\eta\;\chi(\varepsilon)\qquad{(t\to0\text{ at fixed }T)}.
\label{eq:exactform}
\end{equation}
The function $\chi$ solves an in-plane integral equation with
a $k_z$-averaged kernel. We expand it in $\{1,\xi,\xi^2\}$, where
$\xi=(E-\mu)/T$. Section~\ref{sec:eenum} compares this basis with
$\chi=1$ at low temperature. At finite $t$, the miniband energies break the
shift symmetry. We retain those energies in the numerical integral
and use the same three trial functions.

For $\Phi=\sin\eta$ the $\eta$ averages in Eq.~\eqref{eq:I} in this limit are elementary: with $\eta_{2}=\eta_{1}+\phi+\phi'$, $\langle(\Delta\Phi)^{2}\rangle_{\eta_{1}}=\tfrac12|(1-e^{i\phi})(1-e^{i\phi'})|^{2}=2(1-\cos\phi)(1-\cos\phi')$, so that the problem reduces exactly to a 2D e-e collision integral with the effective kernel
\begin{equation}
K(q,q')=4U_{2}(q)-2U_{1}(q)U_{1}(q'),
\label{eq:Keff}
\end{equation}
where
\begin{equation}
U_{1}(q)=\langle V(1-\cos\phi)\rangle_{\phi},\qquad U_{2}(q)=\langle V^{2}(1-\cos\phi)\rangle_{\phi}.
\label{eq:U12}
\end{equation}
At $T\ll\EF$, $\mathcal N=g_{0}t$, giving
\begin{equation}
\Gamma_{zz}^{\rm ee}=\frac{2\pi}{\hbar}\,\frac{I_{\rm 2D}[K]}{g_{0}T}\qquad{(\sqrt{t\EF}\ll T\ll\EF)}.
\label{eq:tau2D}
\end{equation}
Here $I_{\rm 2D}[K]$ is Eq.~\eqref{eq:I} with the interlayer
average replaced by $K(q,q')$. The hopping drops out of
$\Gamma_{zz}^{\rm ee}$ in this limit, while $\sigma_0\propto t^2$
gives $\rho_{zz}^{\rm ee}\propto t^{-2}$. For
$V=A(q)/[C(q)-\cos\phi]$, $A=(2\pi e^2/\kappa q)\sinh qd$
[with a factor $q/(q+\qTF)$ for layer screening] and
$C=\cosh qd$ (bare or layer screening) or
$C=\cosh qd+(\qTF/q)\sinh qd$ (superlattice screening),
\begin{equation}
U_{1}=A\left[1-\sqrt{\frac{C-1}{C+1}}\,\right],\qquad U_{2}=\frac{A^{2}}{(C+1)\sqrt{C^{2}-1}},
\label{eq:U12closed}
\end{equation}
For superlattice screening, $U_2=(2\pi e^2/\kappa)^2F_{zz}$ from
Eq.~\eqref{eq:phizz}, with $\qTF\to\qTF\Pi(q,T)/g_0$ at finite $T$.
For the bare and layer-screened forms,
$U_1=A_0(1-e^{-qd})$ and $U_2=A_0^2\tanh(qd/2)$, with
$A_0=(2\pi e^2/\kappa)/q$ and $(2\pi e^2/\kappa)/(q+\qTF)$,
respectively [Eq.~\eqref{eq:unscr}].

\subsection{Degenerate regime and logarithmic cutoffs}
\label{sec:eedeg}
\label{sec:eewhy}
For $T\ll\EF$ in the flat-miniband limit, head-on collisions sample
transfers near $0$ and $2k_F$, and parallel collisions sample
$q,q'\to0$. With $\chi=1$, the phase-space integral of
Appendix~\ref{app:logcoeff} and Eq.~\eqref{eq:tau2D} give
\begin{equation}
\hbar\Gamma_{zz}^{\rm ee}=\frac{T^{2}}{\EF}
\left[{(\mathcal C_{1}+\mathcal C_{\rm p})}\ln\frac{\EF}{T}+\mathcal C_{0}\right],
\label{eq:C1law}
\end{equation}
where $\mathcal C_0$ is the nonlogarithmic term. The head-on and
parallel coefficients are
\begin{align}
\mathcal C_{1}&=\frac{\pi}{6}\,g_{0}^{2}\big[U_{2}(2k_{F})+U_{2}(0)\nonumber\\
&\qquad-U_{1}(0)U_{1}(2k_{F})\big],\nonumber\\
{\mathcal C_{\rm p}}&{=\frac{\pi}{6}\,g_0^2\big[2U_2(0)-U_1(0)^2\big].}
\label{eq:C1parts}
\end{align}

With layer screening, $V=(2\pi e^2/\kappa)S/(q+\qTF)$ vanishes
linearly as $q\to0$ at fixed $\phi\ne0$. The weight $1-\cos\phi$
in Eq.~\eqref{eq:U12} suppresses the peak near $\phi=0$, giving
$U_1(0)=U_2(0)=0$. Only the $2k_F$ term contributes to the logarithm.
Using $g_0A_0(2k_F)=\qTF/(2k_F+\qTF)=\alpha/(2+\alpha)$,
\begin{equation}
\mathcal C_{1}^{\rm layer}=\frac{\pi}{6}\left(\frac{\alpha}{2+\alpha}\right)^{2}\tanh(k_{F}d).
\label{eq:C1layer}
\end{equation}
The factor $\tanh(k_Fd)$ suppresses the coefficient in
proportion to $k_Fd$ for closely spaced layers and approaches
unity for $k_Fd\gg1$.

With superlattice screening, the interaction at fixed reduced
transfer has the finite limit
$V(0,\phi)=(2\pi e^2d/\kappa)/(1-\cos\phi+\qTF d)$.
Collisions at small in-plane transfer can therefore change the
interlayer current, and $U_1(0)$ and $U_2(0)$ are nonzero. Using
$g_0(2\pi e^2d/\kappa)=\qTF d$, we find
\begin{align}
g_{0}^{2}U_{2}(0)&=\left(\frac{\qTF d}{2+\qTF d}\right)^{3/2},\nonumber\\
g_{0}U_{1}(0)&=\qTF d\left[1-\sqrt{\frac{\qTF d}{2+\qTF d}}\,\right],\nonumber\\
g_{0}^{2}U_{2}(2k_{F})&=\left(\frac{\alpha}{2}\right)^{2}\frac{\sinh^{2}2k_{F}d}{(C+1)\sqrt{C^{2}-1}},\nonumber\\
g_{0}U_{1}(2k_{F})&=\frac{\alpha}{2}\sinh2k_{F}d\left[1-\sqrt{\frac{C-1}{C+1}}\,\right],
\label{eq:C1SL}
\end{align}
with $C=\cosh2k_Fd+(\alpha/2)\sinh2k_Fd$.
Appendix~\ref{app:logcoeff} checks the coefficients numerically.
Equation~\eqref{eq:tauzzee} converts the rate to resistivity.

In units of $k_F^2$, hopping produces a mismatch between the
incoming and outgoing squared-momentum endpoints of order
$(t/\EF)^2$ for head-on collisions and $t/\EF$ for parallel
collisions. The angular cutoffs scale as the square roots of
these mismatches, giving the energy scales $t$ and $\sqrt{t\EF}$,
respectively (Appendix~\ref{app:logcoeff}). For $\chi=1$,
the slope of $\hbar\Gamma_{zz}^{\rm ee}\EF/T^2$ versus
$\ln(\EF/T)$ is $\mathcal C_1+\mathcal C_{\rm p}$ above the
parallel cutoff within the degenerate regime, and $\mathcal C_1$
between the two cutoffs. The leading-logarithmic rate is
\begin{align}
\mathcal L(T,t)&\equiv\mathcal C_1\ln\frac{\EF}{\max(T,c_{\rm h}t)}\nonumber\\
&\quad+\mathcal C_{\rm p}\ln\frac{\EF}{\max(T,c_{\rm p}\sqrt{t\EF})},
\label{eq:eelogs}\\
\hbar\Gamma_{zz}^{\rm ee}&\simeq\frac{T^2}{\EF}
\big[\mathcal L(T,t)+\mathcal B(T,t)\big]\qquad(T\ll\EF),
\label{eq:lowTlog}
\end{align}
where $c_{\rm h}$ and $c_{\rm p}$ are numbers of order unity and $\mathcal B$ contains bounded, nonlogarithmic terms. The max functions specify the asymptotic cutoffs, not the smooth crossover or its nonlogarithmic part, which is evaluated numerically. For $\sqrt{t\EF}\ll T\ll\EF$, $\mathcal B$ approaches $\mathcal C_0$ of Eq.~\eqref{eq:C1law}. For $t\ll T\ll\sqrt{t\EF}$, the saturated parallel term adds $\tfrac12\mathcal C_{\rm p}\ln(\EF/t)$ to the fitted intercept, up to nonlogarithmic terms. Finally, for $T\ll t$,
\begin{equation}
\hbar\Gamma_{zz}^{\rm ee}\simeq\frac{T^2}{\EF}
\left[\left(\mathcal C_1+\frac{\mathcal C_{\rm p}}{2}\right)
\ln\frac{\EF}{t}+O(1)\right].
\label{eq:eeT2}
\end{equation}
Thus the pure $T^2$ law survives, with a logarithmically enhanced coefficient. The parallel contribution vanishes for layer screening; for superlattice screening, neglecting the miniband energy is not a uniform $O(t/\EF)$ approximation in the collinear regions.

For 2D quasiparticles, Chaplik~\cite{Chaplik1971} found a logarithmic
correction to the excitation-energy dependence of the decay rate
at $T=0$. The finite-temperature decay rate
contains a $T^{2}\ln(\EF/T)$ term~\cite{HodgesSmithWilkins1971,GiulianiQuinn1982,ZhengDasSarma1996}.
Quasiparticle lifetimes also enter the theory of tunneling between
two-dimensional electron systems~\cite{JungwirthMacDonald1996}.
Hodges, Smith, and Wilkins inferred a logarithmic resistivity for a
cylindrical Fermi surface by omitting the scattering-in term.
The interlayer coefficients in Eq.~\eqref{eq:C1parts} follow
from the full current-change factor in Eq.~\eqref{eq:I}, which
preserves the in-plane momentum zero mode (Sec.~\ref{sec:eezero}).

\subsection{Nondegenerate regime}
\label{sec:eenondeg}
For $T\gg\EF$ and $T\gg t$, the occupation factors approach
$f_i\simeq e^{(\mu-E_i)/T}$, with $e^{\mu/T}\simeq\EF/T$ and
$1-f_i\simeq1$. For $\chi=1$ and in units $\hbar=k_F=\EF=1$,
integrating over the center-of-mass momentum leaves the
relative-momentum integral below in $I_{\rm 2D}$ with prefactor
$e^{2\mu/T}T/(64\pi^4)$. Here $\bm p=\bm k_1-\bm k_2$ and energy
conservation gives $q'=\sqrt{p^2-q^2}$. With
$\mathcal N=g_0t e^{\mu/T}$, the fugacity cancels in
Eq.~\eqref{eq:invtau}, giving
\begin{equation}
\hbar\Gamma_{zz}^{\rm ee}=\frac{1}{16\pi^{2}}\int_{0}^{\infty}p\,\dd p\,{e^{-p^2/(2T)}}\,G(p),
\label{eq:nd}
\end{equation}
where
\begin{equation}
G(p)=\int_{0}^{p}\frac{\dd q}{\sqrt{p^{2}-q^{2}}}\,K\big(q,\sqrt{p^{2}-q^{2}}\big).
\label{eq:GK}
\end{equation}
For temperature-independent screening and $p\to\infty$,
$G(p)\sim4Q_2/p$ with $Q_2\equiv\int_0^\infty\dd q\,U_2(q)$.
The integral converges because $U_2$ is bounded at small $q$
and decays as $1/q^2$ at large $q$. Equation~\eqref{eq:nd} then gives
\begin{equation}
\hbar\Gamma_{zz}^{\rm ee}\to\frac{Q_{2}}{4\sqrt2\,\pi^{3/2}}\sqrt{T}\qquad(T\to\infty),
\label{eq:sqrtT}
\end{equation}
in the same units. For layer screening in physical units,
$g_{0}^{2}Q_{2}=\qTF\,\gamma(\qTF d)$ with
$\gamma(a)=\int_{0}^{\infty}\dd u\,\tanh(au/2)/(1+u)^{2}$, and
Eq.~\eqref{eq:sqrtT} reads
$\hbar\Gamma_{zz}^{\rm ee}\sim\sqrt{\pi/2}\,\alpha\,\gamma(\qTF d)\sqrt{T\EF}$.
Thus $\rho_{zz}^{\rm ee}\propto\sqrt T$ with fixed screening.
The classical Drude prefactor is proportional to $1/T$, so the
effective current-relaxation rate varies as $T^{-1/2}$.
Finite-momentum and exchange terms slow convergence to the
asymptote, making Eq.~\eqref{eq:nd} useful through the crossover.

With thermal superlattice screening, the long-wavelength 2D
screening parameter is $\qTF(T)\simeq\qTF\EF/T$. The resulting
3D screening cuts off the small-$q$ behavior of $U_2$ at
$q\sim\sqrt{\qTF\EF/(Td)}\propto T^{-1/2}$, so $Q_2(T)$ grows as
$\ln(T/\EF)$ and $\rho_{zz}^{\rm ee}\propto\sqrt{T}\ln(T/\EF)$.
For the bare interaction, $Q_2$ diverges logarithmically.
In the high-temperature equipartition limit, the interlayer
phonon resistivity grows faster than the e-e term, as $T^2$
for DP and $T^{3/2}$ for unscreened PE scattering.

\subsection{The unscreened Coulomb interaction is singular}
\label{sec:eebare}
The singularity of the bare interaction comes from
$q,|q_z|\ll1/d$, where
$V\simeq4\pi e^2/[\kappa d(q^2+q_z^2)]$.
The interlayer weight $1-\cos(q_zd)$ reduces the
$q_z$-averaged squared interaction to $U_2(q)\propto1/q$,
as in Eq.~\eqref{eq:unscr}. In the flat-miniband calculation
with $\chi=1$, the low-temperature phase-space integral
$\int\dd\omega\,\mathcal S(q,\omega)\mathcal S(q,-\omega)$
also varies as $1/q$ for $q\ll T/(\hbar v_F)$
(Appendix~\ref{app:bare}). With the in-plane measure $q\,\dd q$
this gives a logarithmic divergence. Superlattice screening
regularizes the small-$q$ integral. Appendix~\ref{app:bare} gives
the cutoff-dependent rates and numerical check.

%==================================================================
\begin{wideillustration}{figure}
\section{Numerical results}
\label{sec:results}
%==================================================================

\subsection{Impurity and phonon scattering}
\label{sec:resph}
We use $s=0.1$ ($\TBG/\EF=0.4$), $\alpha=4$, $k_Fw_L=0.2$,
and $k_Fd=1$, $2$, $10$. We integrate the impurity and phonon
rates by quadrature and obtain the conductivities from
Eqs.~\eqref{eq:sigma2D}--\eqref{eq:szz}
(Appendix~\ref{app:num}).

\includegraphics[width=\textwidth]{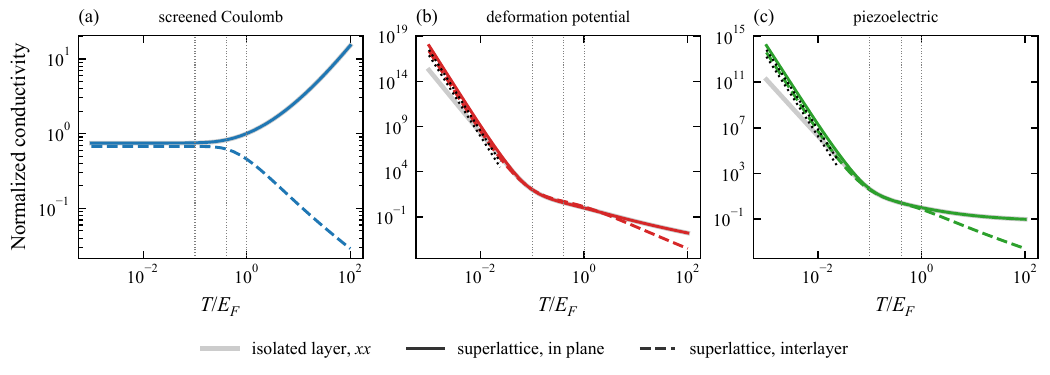}
\caption{Superlattice conductivities for $k_{F}d=2$: The superlattice curves are $d\sigma_{xx}$ (solid) and
$d\tilde\sigma_{zz}$ (dashed), with
$\tilde\sigma_{zz}=\mathcal A\sigma_{xx}$. These have sheet units
and are compared with the isolated layer (gray). Each curve is
divided by the isolated-layer sheet conductivity at $T=\EF$ for
the same mechanism. The numerical phonon curves use the RTA. Dotted black lines: leading inelastic BG asymptotes with three-dimensional screening, obtained from Eqs.~\eqref{eq:BG3D} and \eqref{eq:BG3Dzz} using the conductivity factor $I_m/J_m$. Vertical lines: $T_{d}=0.1\,\EF$, $\TBG=0.4\,\EF$, $\EF$.}
\label{fig:SL}
\end{wideillustration}

Figure~\ref{fig:SL} compares the superlattice conductivities with the
isolated-layer baseline, whose full crossover is shown in
Fig.~\ref{fig:layer}. For Coulomb scattering, $d\sigma_{xx}$ is close to the
isolated-layer sheet conductivity, while $\tilde\sigma_{zz}$
decreases toward $T^{-1/2}$ above $T\sim\EF$
with fixed screening. For phonons, the stronger suppression
of small-$Q$ scattering by 3D screening gives higher conductivities
at low $T$. Below $T_d$, both directions follow $T^{-9}$ (DP) and
$T^{-7}$ (PE), with $\tilde\sigma_{zz}/\sigma_{xx}\to1/(k_Fd)^2$. At $T=10^{-3}\EF$,
the numerical phonon conductivities agree with the analytic deep-BG
asymptotes within $6\%$ when both are evaluated in the RTA
(Table~\ref{tab:valid}).

\begin{wideillustration}{table}
\caption{Asymptotic conductivity exponents for fixed impurity
screening and for bulk phonons with the screening conditions of
Sec.~\ref{sec:phonons}. The high-temperature impurity row assumes
$T\gg\max(1,\alpha^2,D^{-2})\EF$. The in-plane impurity powers
have subleading logarithmic corrections. The DP equipartition
anisotropy $\mathcal A\simeq1$ also assumes $d\gg w_L$.}
\label{tab:exps}
\begin{ruledtabular}
\begin{tabular}{lccccc}
Mechanism & regime & isolated layer & SL $\sigma_{xx}$ & SL $\sigma_{zz}$ & $\mathcal A$\\
\hline
Coulomb & $T\ll\EF$ & $T^{0}$ & $T^{0}$ & $T^{0}$ & $\mathcal A(0)$, Eqs.~\eqref{eq:phixx}--\eqref{eq:phizz}\\
Coulomb & nondegenerate & $T^{1}$ & $T^{1}$ & $T^{-1/2}$ & $\propto T^{-3/2}$, Eq.~\eqref{eq:Chigh}\\
DP & $T\ll T_{d},\TBG$ & $T^{-7}$ & $T^{-9}$ & $T^{-9}$ & $1/(k_{F}d)^{2}$\\
DP & $T_{d}\ll T\ll\TBG$ & $T^{-7}$ & $T^{-7}$ & $T^{-5}$ & $\propto T^{2}$, Eq.~\eqref{eq:Awin}\\
DP & $\TBG,T_{w}\ll T\ll\EF$ & $T^{-1}$ & $T^{-1}$ & $T^{-1}$ & $\simeq1$ (unscreened), Eq.~\eqref{eq:EPDP}\\
PE & $T\ll T_{d},\TBG$ & $T^{-5}$ & $T^{-7}$ & $T^{-7}$ & $1/(k_{F}d)^{2}$\\
PE & $T_{d}\ll T\ll\TBG$ & $T^{-5}$ & $T^{-5}$ & $T^{-3}$ & $\propto T^{2}$, Eq.~\eqref{eq:Awin}\\
PE & $\TBG,T_w\ll T\ll\EF$ & $T^{-1}$ & $T^{-1}$ & $T^{-1}$ & $O(1)$\\
\end{tabular}
\end{ruledtabular}
\end{wideillustration}

\begin{wideillustration}{figure}
\includegraphics[width=\textwidth]{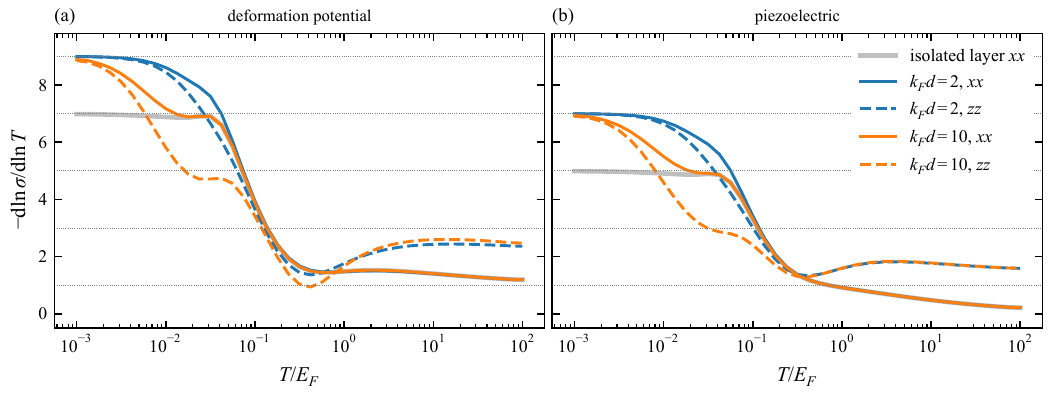}
\caption{Local RTA exponent $-\dd\ln\sigma/\dd\ln T$ for DP and PE scattering: isolated layer (gray), superlattice with $k_{F}d=2$ (blue) and $k_{F}d=10$ (orange), in plane (solid) and interlayer (dashed). Horizontal lines mark the integer exponents. The plateaus at $9$/$7$ ($T\ll T_{d}$), $7$/$5$ (in plane, $T_{d}\ll T\ll\TBG$), and $5$/$3$ (interlayer, same window) are those of Eqs.~\eqref{eq:BG2D}--\eqref{eq:BGwin}.}
\label{fig:exponents}
\par\smallskip
\noindent For $k_Fd=2$, the window between $T_d$ and $\TBG$ is too
narrow for a distinct intermediate plateau. The intermediate
plateaus are visible for $k_Fd=10$.
\par\medskip
\includegraphics[width=\textwidth]{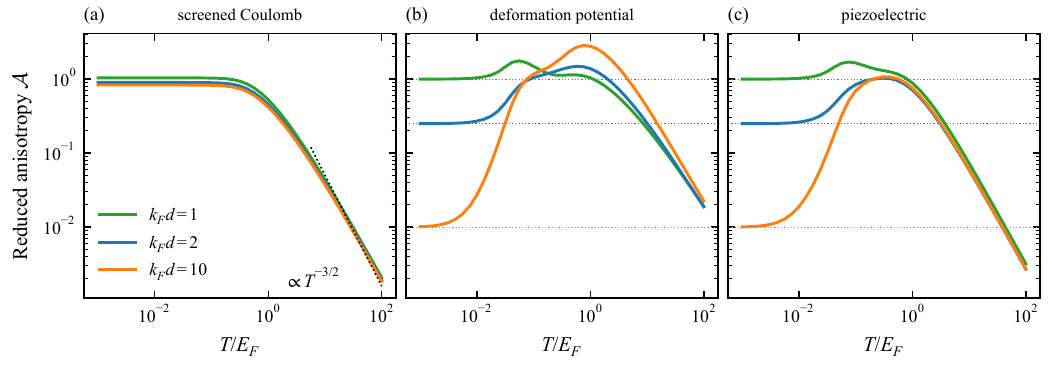}
\caption{Reduced anisotropy $\mathcal A$, Eq.~\eqref{eq:A}, for $k_{F}d=1$, $2$, $10$. Dotted horizontal lines: universal low-temperature phonon limit $1/(k_{F}d)^{2}$, Eq.~\eqref{eq:Auniv}. The Coulomb anisotropy collapses as $T^{-3/2}$, Eq.~\eqref{eq:Chigh}.}
\label{fig:aniso}
\end{wideillustration}

\emph{Anisotropy} (Fig.~\ref{fig:aniso}).
For impurities at $\alpha=4$, the residual $\mathcal A$ ranges
from $0.83$ to $1.04$. At high $T$ it approaches the
$T^{-3/2}$ law, with a local slope of about $-1.4$ at $100\EF$.
For phonons, $\mathcal A$ approaches $1/(k_Fd)^2$ at low $T$,
rises through the BG crossover, and decreases in the classical
regime. It can exceed unity during the crossover.

\begin{figure}[!tbp]
\includegraphics[width=\columnwidth]{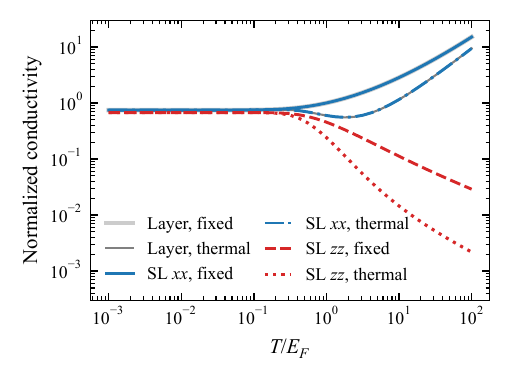}
\caption{Effect of temperature-dependent screening, $\qTF(T)=\qTF(1-e^{-\EF/T})$, on Coulomb-limited transport (isolated layer and $k_{F}d=2$ superlattice), compared with fixed $\qTF$. The curves use the normalization of Fig.~\ref{fig:SL},
with the isolated-layer sheet conductivity at $T=\EF$ as the reference.
For each screening model, the isolated-layer and superlattice in-plane curves nearly overlap.}
\label{fig:qTF}
\end{figure}

Long-wavelength thermal screening leaves the high-temperature increase
of the in-plane impurity conductivity and adds a logarithmic suppression
to the interlayer conductivity, $\sigma_{zz}\propto T^{-1/2}/\ln(T/\EF)$
(Fig.~\ref{fig:qTF} and Appendix~\ref{app:thermal_impurity}).

\subsection{Electron-electron scattering}
\label{sec:eenum}
We solve the energy constraint for the magnitude of $\bm q$
and evaluate the remaining seven-dimensional integral by
importance sampling. Appendix~\ref{app:mc} gives the sampling
procedure and a deterministic benchmark for the flat-miniband
direct term. The variational basis is $\sin\eta\times\{1,\xi,\xi^2\}$.
Reported Monte Carlo errors are typically at the percent level.
Unless indicated, $\alpha=\sqrt2$, $k_Fd=1$, and $t=0.01\EF$. For the parameters in Fig.~\ref{fig:eemain},
the rates with $\chi=1$ differ from the three-function results by
less than $5\%$ at all sampled temperatures with $T/\EF\le0.1$
for both screening models.

\begin{wideillustration}{figure}
\begin{minipage}[t]{0.482\textwidth}
\vspace{0pt}
\includegraphics[width=\columnwidth]{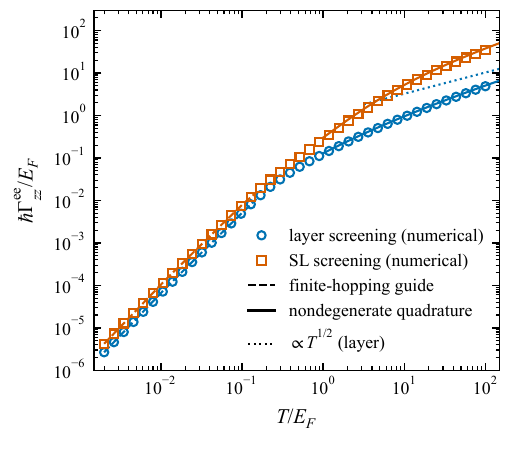}
\caption{Normalized interlayer electron-electron resistivity,
$\hbar\Gamma_{zz}^{\rm ee}/\EF=\hbar\sigma_0\rho_{zz}^{\rm ee}/\EF$
[Eq.~\eqref{eq:tauzzee}], for layer and superlattice screening.
The symbols show the variational Monte Carlo results for
$\alpha=\sqrt2$, $k_Fd=1$, and $t=0.01\EF$, with basis
$\sin\eta\times\{1,\xi,\xi^2\}$. Dashed lines give the finite-$t$
guide from Eq.~\eqref{eq:lowTlog} with $c_{\rm h}=c_{\rm p}=1$
and a constant offset fixed at the lowest numerical temperature.
Solid lines give the nondegenerate quadrature, Eq.~\eqref{eq:nd},
and the dotted line gives the fixed layer-screening $T^{1/2}$
asymptote, Eq.~\eqref{eq:sqrtT}. In the nondegenerate limit the
effective current-relaxation rate is $(\EF/T)\Gamma_{zz}^{\rm ee}$.
Electron-electron collisions alone give zero in-plane dc resistivity
in the parabolic-band model [Eq.~\eqref{eq:rhoxx0}].}
\label{fig:eemain}
\end{minipage}\hfill
\begin{minipage}[t]{0.482\textwidth}
\vspace{0pt}
\includegraphics[width=\columnwidth]{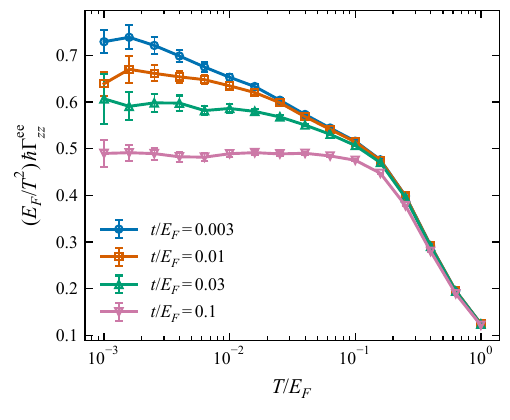}
\caption{Dependence on the interlayer hopping. $(\EF/T^{2})\,\hbar\Gamma_{zz}^{\rm ee}$ versus $T/\EF$ for $t/\EF=0.003$, $0.01$, $0.03$, $0.1$ (layer screening, $\alpha=\sqrt2$, $k_{F}d=1$, trial function $\Phi=\sin\eta$). Error bars show Monte Carlo standard errors. The logarithmic growth toward low $T$ saturates for $T\lesssim t$, Eq.~\eqref{eq:lowTlog}, where the e-e interlayer resistivity becomes a pure $T^{2}$ law. In the units of Eq.~\eqref{eq:tauzzee}, $\Gamma_{zz}^{\rm ee}$ is independent of $t$ to leading order for $t\ll T$.}
\label{fig:eetdep}
\end{minipage}
\par\medskip

The numerical interlayer resistivity connects the degenerate and
nondegenerate limits (Fig.~\ref{fig:eemain}). It is nearly linear
over $0.5\lesssim T/\EF\lesssim5$ with layer screening and
$5\lesssim T/\EF\lesssim40$ with superlattice screening
(Fig.~\ref{fig:eelin}). Comparing these crossover intervals with
experiment requires a separate miniband coherence check
(Sec.~\ref{sec:discvs}).
\par\smallskip
For layer screening and $t\ll T$, the rates in Fig.~\ref{fig:eetdep}
approach the flat-miniband result, giving $\rho_{zz}^{\rm ee}\propto t^{-2}$
to leading order. Appendix~\ref{app:logcoeff} gives the separate
numerical check of Eq.~\eqref{eq:eeT2} in the $T\ll t$ regime.
\par\smallskip
Figure~\ref{fig:eelow} varies $T$ at fixed $t$. We fit only
$0.002\le T/\EF\le0.02$. In this range the leading-log model
has a saturated parallel term, so the slope against $\ln(\EF/T)$
tests the head-on coefficient $\mathcal C_1$.

\par\smallskip
{\centering\includegraphics[width=0.78\textwidth]{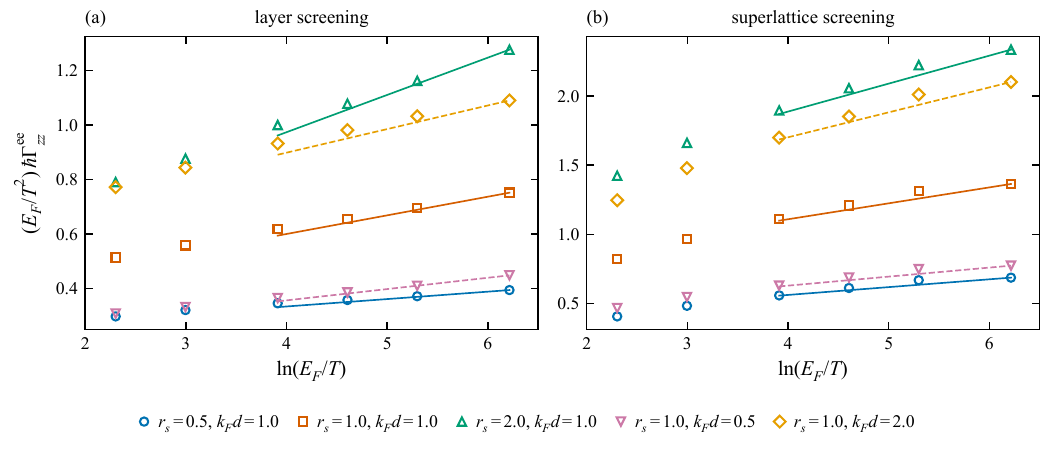}\par}
\caption{Degenerate regime. $(\EF/T^{2})\,\hbar\Gamma_{zz}^{\rm ee}$ versus $\ln(\EF/T)$ for layer and superlattice screening and several values of $r_s$ and $k_Fd$, with $\alpha=\sqrt2\,r_s$ and $t=0.001\EF$. In the intermediate window $t\ll T\ll\sqrt{t\EF}$, the $T^{2}\ln(\EF/T)$ law is a straight line; the thin lines have the head-on slope $\mathcal C_{1}$ of Eqs.~\eqref{eq:C1parts}--\eqref{eq:C1SL} and are anchored at the lowest temperature. The lines span the fit window of Table~\ref{tab:C1C0}.}
\label{fig:eelow}
\end{wideillustration}

\begin{wideillustration}{figure}
\noindent The fitted slopes (Table~\ref{tab:C1C0}) are within $5\%$
of $\mathcal C_1$ for superlattice screening and $8$--$31\%$ below it
for layer screening. The rate in Fig.~\ref{fig:eelow} increases more
strongly with layer spacing under superlattice screening.

\subsection{Combined transport with GaAs parameters}
\label{sec:gaas}
\label{sec:eecombine}
We use GaAs parameters to estimate where the interlayer e-e and
impurity contributions become comparable and to check whether
the quasiparticle linewidth remains small compared with the
hopping energy at the crossing (Fig.~\ref{fig:gaas}).

{\centering\includegraphics[width=0.82\textwidth]{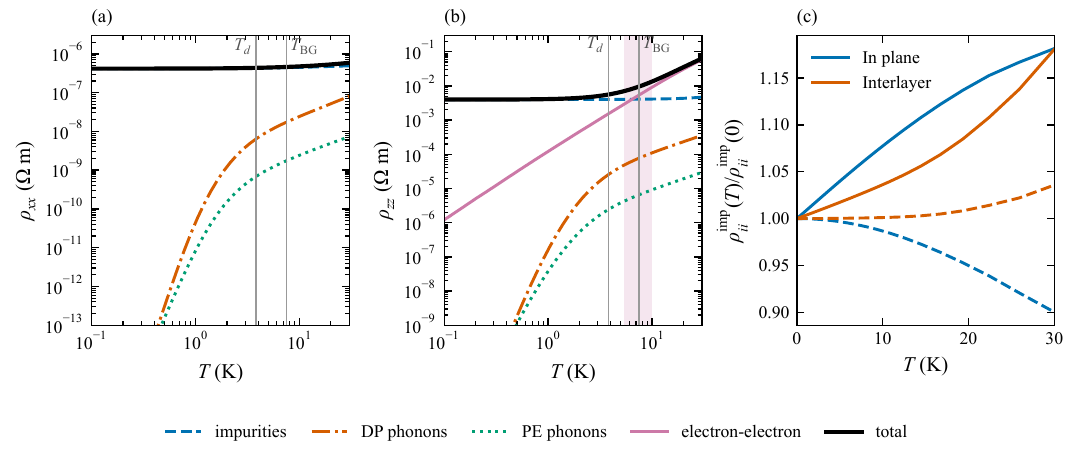}\par}
\caption{In-plane (a) and interlayer (b) resistivities for the illustrative GaAs model (Sec.~\ref{sec:gaas}).
The curves show contributions from charged impurities, deformation-potential (DP) phonons,
piezoelectric (PE) phonons, and electron-electron scattering in panel (b), along with the total resistivity
[Eqs.~\eqref{eq:rhoxxtot} and \eqref{eq:rhozztot}]. Panels (a) and (b) use finite-$q$, finite-temperature impurity screening. Panel (c) compares the normalized impurity resistivities from that calculation (solid) with the fixed Thomas--Fermi results (dashed). In (a) and (b), the vertical lines mark $T_{d}=3.8$~K and $\TBG=7.5$~K. All curves in (b) use the coherent miniband model. The shaded interval marks where the estimated full width and half width bracket $t$. Parameters: $m^{*}=0.067m_{e}$, $\kappa=12.9$, $n=2.4\times10^{11}$~cm$^{-2}$, $d=8$~nm, phonon form-factor length $w_{L}=4$~nm, $t=0.01\EF$, $v_{s}=4$~km/s, $\Xi=12$~eV, $eh_{14}/\kappa=1.2\times10^{9}$~eV/m, $\bar A=0.6$, $\rho=5.3$~g/cm$^{3}$, $n_{i}=1.3\times10^{9}$~cm$^{-2}$.}
\label{fig:gaas}
\end{wideillustration}

For impurities and phonons, we add the inverse relaxation
times at each energy before averaging in Eqs.~\eqref{eq:sxx} and
\eqref{eq:szz}, giving $\rho_{ii}^{\rm imp+ph}$. Along $z$ we
then add the independently calculated e-e resistivity using
Matthiessen's rule. This step neglects the different energy
dependence of the collision operators. In plane we neglect
their interplay. The resulting approximation is
\begin{align}
\rho_{xx}(T)&={\rho_{xx}^{\rm imp+ph}(T)},\label{eq:rhoxxtot}\\
{\rho_{zz}(T)}&{\simeq\rho_{zz}^{\rm imp+ph}(T)
+\rho_{zz}^{\rm ee}(T)},\label{eq:rhozztot}
\end{align}
with $\rho_{zz}^{\rm ee}$ from Eq.~\eqref{eq:tauzzee}.
The GaAs curves use the finite-$t$ numerical rate.

We take $w_L=4$~nm as an
effective length in the phonon form factor, use zero-thickness
sheets for the Coulomb matrix elements, and specify $t$ independently.
If used as literal layer orbitals at this period, the translated
Fang--Howard envelopes would have nearest-neighbor overlap
$(1+d/(2w_L))e^{-d/(2w_L)}\simeq0.74$. Moreover, $2k_Fw_L\simeq0.98$,
so a physical layer of this extent could have substantial Coulomb
form-factor corrections near $2k_F$. Quantitative predictions for a
specific structure require calculating localized orbitals, finite-width
Coulomb matrix elements, and hopping from its confinement profile.
We calibrate the impurity density to the zero-temperature in-plane
mobility $\mu_{\rm mob}=5\times10^5$~cm$^2$/Vs. For these parameters,
$\EF/\kB=99.5$~K and $t/\kB\simeq1$~K. Appendix~\ref{app:gaas_details}
gives the remaining calibration details.

For impurity screening, we compare the fixed Thomas--Fermi
approximation $\Pi(0,0)=g_0$ with the finite-$q$ static
polarizability $\Pi(q,T)$ of an isolated layer at the same
density. Both calculations integrate over scattering momentum in
the same layered dielectric function. At $T=0$ the allowed
transfers satisfy $q\le2k_F$ and $\Pi(q,0)=g_0$, so both use
the same mobility calibration. We use the same fixed-screening
RTA phonon rates and the same numerical e-e rate with superlattice
screening in both calculations.

The residual in-plane resistivity is $\rho_{xx}(0)=4.2\times10^{-7}\,\Omega$\,m
from $d/(ne\mu_{\rm mob})$.
The in-plane impurity resistivity decreases with temperature for
fixed screening and increases with finite-$q$ screening
[Fig.~\ref{fig:gaas}(c)]. With fixed
screening, thermal averaging favors carriers with longer transport
times at higher energies. Thermal rounding of the polarizability
near $2k_F$ weakens screening of large-angle collisions, which carry
a large in-plane transport weight~\cite{GoldDolgopolov1986,DasSarmaHwang1999,DasSarmaHwangZutic2000}.
The resulting increase in scattering outweighs the thermal
averaging effect in the finite-$q$ calculation.

{\clubpenalty=10000\relax
The residual interlayer impurity resistivity is
\mbox{$\rho_{zz}^{\rm imp}(0)=4.0\times10^{-3}\,\Omega\,\mathrm{m}$}, about $10^4$
times $\rho_{xx}(0)$ [Fig.~\ref{fig:gaas}(b)]. Small in-plane
transfers also relax the interlayer current, so thermal screening
near $2k_F$ has less effect on this component at low temperature.
The phonon contribution lies well below the e-e contribution
over the plotted temperature range.\par}

In the coherent calculation, the e-e and impurity contributions
cross near $6.4$~K for both screening models. We estimate the full
quasiparticle width $\mathcal W=\hbar(\Gamma_{\rm qp}^{\rm ee}
+\Gamma_{\rm qp}^{\rm imp}+\Gamma_{\rm qp}^{\rm ph})$ by adding
thermally averaged inverse lifetimes without transport weights.
At the crossing with finite-$q$ screening, $\mathcal W/\kB
\simeq1.18$~K is comparable to $t/\kB\simeq1$~K. As $T\to0$, $\mathcal W_{\rm imp}/t\simeq0.52$, making coherent
miniband transport marginal even at low temperature. The shaded
interval in Fig.~\ref{fig:gaas}(b) extends from $\mathcal W=t$
near $5.4$~K to $\mathcal W/2=t$ near $10$~K.
Appendix~\ref{app:gaas_details} gives the quantitative comparisons.

%==================================================================
\section{Discussion}
\label{sec:discussion}
%==================================================================

\subsection{Transport anisotropy and experimental implications}
\label{sec:discvs}
The GaAs crossing in Fig.~\ref{fig:gaas}(b) lies near the limit of
the coherent miniband calculation, which requires a linewidth small
compared with $t$~\cite{McKenzieMoses1998}. Determining whether the
e-e contribution overtakes impurity scattering in a particular sample
requires an interlayer transport model valid in this regime. The
near-linear intervals in Fig.~\ref{fig:eelin} require the same
coherence check before comparison with experiment.

The impurity and phonon anisotropies in Table~\ref{tab:exps} reflect
the momentum dependence of the transport weights in
Eq.~\eqref{eq:weights}. A common relaxation time is recovered for
short-range scattering localized to the layers
(Sec.~\ref{sec:coulomb}). For bulk phonons the interlayer weight
crosses over from quadratic suppression to an average of order
unity as $q_Td$ grows.
If the change in phonon exponents can be resolved experimentally,
the crossover near $T_d$ provides an estimate of $d$ given $v_s$.

Cuprate transport raises related questions about interlayer
coherence, interplanar disorder, and anisotropic
scattering~\cite{McKenzieMoses1998,RojoLevin1993,Hussey2003}.
Quantitative comparisons would require material-specific bands
and scattering, as well as a separate treatment of strong
correlations~\cite{AndersonScience1987}.

\subsection{Scope and limitations}
\label{sec:caveats}
The numerical phonon crossover curves, including the GaAs example,
use the quasi-elastic RTA of Eqs.~\eqref{eq:tauph} and \eqref{eq:P}.
For the isolated-layer rate this is the approximation of Eq.~(39)
of Ref.~\onlinecite{KawamuraDasSarma1992}. Appendix~\ref{app:BG}
gives the inelastic prefactor in the deep BG regime. Quantitative
results near $\TBG$ would require solving the full phonon Boltzmann
equation. For the parameters of Sec.~\ref{sec:resph}, phonons with
$q_z\sim1/w_L$ have energies $\sim T_w\approx\EF$, making the
quasi-elastic momentum approximation least accurate at $T\sim\EF$.
Section~\ref{sec:transportweights} gives the validity conditions
for neglecting miniband-energy changes.

At low $T$, the $2k_F$ contribution to $\mathcal C_1$ probes the
static response.
Dynamical screening can change $\mathcal C_0$ and, with superlattice
screening, the forward contribution to $\mathcal C_1$ and the
parallel coefficient $\mathcal C_{\rm p}$.

The model uses a single sound speed and an angle-averaged piezoelectric coupling. Quantitative phonon rates in GaAs require the distinct longitudinal and transverse sound speeds and the angular dependence of the couplings.
Polar optical phonons have energy $\hbar\omega_{\rm LO}\approx36$~meV
and are thermally suppressed over the range considered in the GaAs
example. Interface roughness would add elastic resistivity and
single-particle broadening.

Determining the e-e contribution to the in-plane resistivity in this
parabolic-band model requires treating e-e and momentum-relaxing
collisions together.
A nonparabolic lattice band can also allow in-plane umklapp, with a
contribution set by the Fermi surface and scattering matrix elements.
The corresponding interlayer thermal transport and Lorenz ratio remain
open.

%==================================================================
\section{Conclusion}
\label{sec:conclusion}
%==================================================================
The interlayer transport weight $1-\cos(q_zd)$ leads to different
temperature dependences for the two current directions. At high
temperatures with fixed impurity screening, $\sigma_{xx}\propto T$
and $\sigma_{zz}\propto T^{-1/2}$. For bulk acoustic phonons,
the crossover at $T_d=\hbar v_s/(\kB d)$ separates the deep BG
regime with strong three-dimensional screening, where both
directions have the same temperature powers and
$\sigma_{zz}/\sigma_{xx}\to(t/\EF)^2$, from the window
$T_d\ll T\ll\TBG$ with weaker interlayer powers.

Electron-electron collisions conserve the in-plane current in the
parabolic-band model. Finite interlayer dc resistivity from these
collisions requires umklapp. With superlattice screening, finite
hopping cuts off the head-on and parallel $T^2\ln(\EF/T)$ terms
at $T\sim t$ and $T\sim\sqrt{t\EF}$, respectively, leaving a
$T^2$ law at $T\ll t$.

For the illustrative GaAs parameters, the coherent model places the
crossover between impurity and electron-electron contributions to
interlayer resistivity near $6.4$~K, where the estimated linewidth is
comparable to the hopping energy.

\acknowledgments
This work is supported by the Laboratory for Physical Sciences through the Condensed Matter Theory Center (CMTC) at the University of Maryland. AI assistance was used in this work through Anthropic Claude Fable 5 for numerics/figures/checking/editing. The authors take full responsibility.

\appendix
\section{Bloch--Gr\"uneisen phonon prefactors}
\label{app:BG}
In the quasi-elastic kinematics of Sec.~\ref{sec:phonons},
write the perturbation as a current harmonic times an energy
amplitude $\chi(y)$, with $y=(E-\mu)/T$. At zero angular
deflection the collision form contains
$[\chi(y)-\chi(y\pm x)]^2$, where $x=\hbar\omega/T$.
The zero mode is constant in energy. When the deflection of
the harmonic is small, the first-order term averages to zero
and the relaxation is quadratic in $q/k_F$ in plane or $q_zd$
along $z$. Projecting onto the constant energy amplitude
therefore gives the leading angular relaxation rate.

With $f(y)=1/(e^y+1)$, the projected Pauli factor is
\begin{equation}
\int_{-\infty}^{\infty}\dd y\,f(y)[1-f(y)]P(y,x)
=\frac{2x e^x}{(e^x-1)^2}.
\end{equation}
For the normalized thermal weight $f(y)[1-f(y)]$, the absorption
integral $\int\dd y\,f(y)[1-f(y+x)]=x/(1-e^{-x})$ and detailed
balance give equal projected absorption and emission terms.
The radial rate integral then
contains $J_m$ instead of $I_m$, so the conductivity is the
Fermi-energy Drude result multiplied by
$I_m/J_m=2(1-2^{-(m+1)})/(m+1)$.
The RTA factor in Eq.~\eqref{eq:cm} is
$c_{m}=\int\dd y\,f(1-f)\,G_{m}(0)/G_{m}(y)$, with
$G_{m}(y)=\int_{0}^{\infty}x^{m}P(y,x)\,\dd x$.
This gives $c_{2}=0.7491$, $c_{4}=0.6915$, $c_{6}=0.6741$,
and $c_{8}=0.6688$.

The ratio of the RTA conductivity to the inelastic conductivity is $c_mJ_m/I_m$.
In the regime with three-dimensional screening (Sec.~\ref{sec:BGSL}),
the RTA conductivities are larger by factors of $3.02$ (DP) and
$2.38$ (PE).

\section{Numerical methods and validation}
\label{app:num}
\subsection{Impurity and phonon quadratures}
For each temperature, $\tau_{i}(E,T)$ is computed on 160 energies covering the thermal window [linear in $E$ for $T<0.25\,\EF$, geometric otherwise]. The phonon rates use a geometric grid in $\theta$ (220 points from $10^{-4}\min(q_{T}/k_{F},1)$ to $\pi$) and the union of a 250-point geometric grid and a uniform grid in $q_z$, targeting 24 uniform points per period $2\pi/d$ in the superlattice and capped at 2500 uniform points, extending to $\min(60q_{T},25/w_{L})$. The Coulomb rates use the closed-form $\phi$ averages and a 4000-point $\theta$ grid clustered at small angles. The GaAs polarizability grid is refined near the rounded $2k_F$ cusp. The conductivities are obtained by trapezoidal integration with the isolated-layer chemical potential, Eq.~\eqref{eq:mu}.

\subsection{Isolated-layer crossover and numerical validation}

\begin{figure}[!tbp]
\includegraphics[width=\columnwidth]{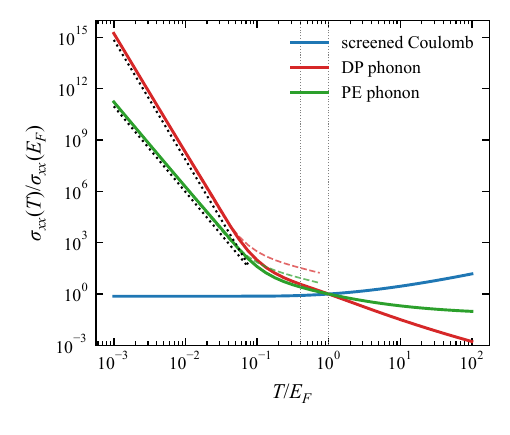}
\caption{Conductivity of an isolated 2D layer for the three mechanisms, each normalized to its value at $T=\EF$, computed with the Pauli-blocked quasi-elastic rates in the RTA (solid). Dotted: leading inelastic BG asymptotes, Eq.~\eqref{eq:sBG2D}, using the same RTA normalization at $T=\EF$. Dashed: BG interpolation with $\tau^{-1}\propto T^n\int_0^{\TBG/T}z^n e^z(e^z-1)^{-2}\,\dd z$, where $n=7$ (DP) and $5$ (PE), scaled to the RTA curve at the lowest temperature for shape comparison. Vertical lines mark $\TBG=0.4\,\EF$ and $\EF$. Parameters: $s=0.1$, $\alpha=4$, $k_{F}w_{L}=0.2$.}
\label{fig:layer}
\end{figure}

The BG interpolation overestimates the RTA conductivity near
$\TBG$ in Fig.~\ref{fig:layer}. The local exponent
$\dd\ln\sigma/\dd\ln T$ changes from about $-1.49$ (DP) and
$-1.19$ (PE) just above $\TBG$ to $-1.19$ and $-0.21$ at $100\EF$.

At $T=0.04\EF$ and $k_Fd=10$, the
conductivities exceed the intermediate-window RTA asymptotes by
about $13$--$34\%$. The impurity
angular averages agree with direct $\phi$ quadrature, and the
energy-resolved rates approach Eqs.~\eqref{eq:Ruth} and
\eqref{eq:tauzzC} in their respective limits.

\begin{table}[t]
\caption{Ratio of numerical to analytical BG conductivity within the RTA at $T=10^{-3}\EF$ (Eqs.~\eqref{eq:cm}, \eqref{eq:BG2D}, \eqref{eq:BG3D}, \eqref{eq:BG3Dzz}).}
\label{tab:valid}
\begin{ruledtabular}
\begin{tabular}{lcccc}
 & DP, $xx$ & DP, $zz$ & PE, $xx$ & PE, $zz$\\
\hline
isolated layer & $1.015$ & --- & $1.010$ & ---\\
SL, $k_{F}d=2$ & $1.0011$ & $1.0021$ & $1.0002$ & $1.0008$\\
SL, $k_{F}d=10$ & $1.041$ & $1.057$ & $1.025$ & $1.035$\\
\end{tabular}
\end{ruledtabular}
\end{table}

\subsection{Long-wavelength thermal screening of impurities}
\label{app:thermal_impurity}

The long-wavelength static response of a 2D parabolic band gives
$\qTF(T)=\qTF(1-e^{-\EF/T})$.
For $T\gg\EF$ this reduces to $\qTF\EF/T$. Comparing it with
the thermal electron wave vector $k_F\sqrt{T/\EF}$ gives a
Rutherford crossover scale $T\sim\alpha^{2/3}\EF$ when
$\alpha\gg1$. In the interlayer channel, once $\qTF(T)d\ll1$,
the small-$q$ average in Eq.~\eqref{eq:phizz} gives
$c_{zz}\sim(D/4)\ln[1/(\qTF(T)d)]$. The interlayer
conductivity falls asymptotically as $T^{-1/2}/\ln(T/\EF)$ and
the in-plane conductivity rises.

\subsection{Electron-electron Monte Carlo integration}
\label{app:mc}

Take $\bm k_1$ along $x$ and $\bm q=q\hat{\bm n}$.
In units $\hbar^2/(2m^*)=1$, energy conservation gives
$2q^2+2bq+\Delta w=0$, where
$b=\hat{\bm n}\cdot(\bm k_1-\bm k_2)$ and
$\Delta w=w_3+w_4-w_1-w_2$. Each positive root contributes
the radial Jacobian $q/|4q+2b|$. We sample
$\eta_1,\eta_2,\phi$ and the azimuths of $\bm k_2,\bm q$
uniformly. Each in-plane energy is sampled from an equal
mixture of a Fermi-derivative density on the real line and
a Fermi density restricted to $\varepsilon\ge0$, with
chemical potential $\mu-w(\eta_i)$. Negative energies
receive zero weight. The occupation product
$f_1f_2(1-f_3)(1-f_4)$ is divided by the two energy proposal
densities. An umklapp event has
$\eta_1+\eta_2-\eta_3-\eta_4=\pm2\pi$ after reducing
$\eta_3,\eta_4$ to the zone. The main transport runs use
$8\times10^6$ samples per temperature.

The quasiparticle rates omit $(\Delta\Phi)^2$.
At fixed state 1, the outgoing occupation factor is
$f_2(1-f_3)(1-f_4)$ and the inverse factor is
$(1-f_2)f_3f_4$. Detailed balance gives
$R_{\rm in}/R_{\rm out}=f_1/(1-f_1)$. The thermal average
of $R_{\rm out}+R_{\rm in}$ therefore uses
$f_1f_2(1-f_3)(1-f_4)/(T\mathcal Z)$, where
$\mathcal Z=\langle f(w(\eta))\rangle_\eta$ normalizes
the $-\partial f_1/\partial E_1$ weight. The outgoing-only
average has an additional factor $1-f_1$. We use
$2\times10^6$ samples per temperature for the inverse lifetime;
the outgoing-rate comparison uses the main transport runs.

For the driving vector $\mathcal N$ in the basis $\sin\eta\,\xi^j$
($j=0,1,2$), we integrate the energy moments of $-\partial f/\partial\xi$
analytically from $\xi=[w(\eta)-\mu]/T$ to infinity at each $\eta$,
then evaluate the angular average numerically.

\subsection{Deterministic check}
In the limit $t\to0$ for $\Phi=\sin\eta$, the direct term of
$I_{\rm 2D}$ reduces to
$\int\dd^2q/(2\pi)^2\,4U_2(q)\int\dd\omega\,
\mathcal S(q,\omega)\mathcal S(q,-\omega)$ with the 2D phase-space
function in units $\hbar^2/(2m^*)=1$,
\begin{align}
\mathcal S(q,\omega)&=\int\frac{\dd^{2}k}{(2\pi)^{2}}f(\varepsilon_{\bm k})[1-f(\varepsilon_{\bm k+\bm q})]\,\delta(\omega-\varepsilon_{\bm k+\bm q}+\varepsilon_{\bm k})\nonumber\\
&=\frac{1}{4\pi^{2}q}\int_{0}^{\infty}\dd k_{\perp}\,f(\epsilon_{\perp})\,[1-f(\epsilon_{\perp}+\omega)],
\end{align}
where $\epsilon_{\perp}=a^{2}+k_{\perp}^{2}$ and
$a=(\omega-q^{2})/(2q)$. Integrating the delta function along
$\bm q$ gives $1/(2q)$, and both signs of $k_\perp$ contribute.
The Monte Carlo evaluation of the same direct term agrees with
this deterministic quadrature to $0.2\%$ at $T=0.1\EF$.

\subsection{Crossover fits and lifetime diagnostics}

{\parskip=2pt\relax
{\samepage
At $T=100\EF$, Eq.~\eqref{eq:nd} agrees with the matching
$\chi=1$ Monte Carlo rates within $1\%$ for both screening models.
It exceeds the three-function variational rates by $3.6\%$ for
layer screening and $7.8\%$ for superlattice screening.\par}

The local exponent varies between about
$0.83$ and $1.13$ over the fitted intervals in Fig.~\ref{fig:eelin}.

With superlattice screening, $\Gamma_{\rm out}$ and $\Gamma_{zz}^{\rm ee}$
differ by about $20\%$ of $\Gamma_{\rm out}$ at $T=0.097\EF$.
The inverse lifetime is $1.55$--$1.9$ times $\Gamma_{zz}^{\rm ee}$
at the lifetime points in Fig.~\ref{fig:eeumk}(b). With layer screening,
a narrow peak persists near $\phi=0$ at small $q$, making the lifetime
integral singular. The current-change weight regularizes the transport integral.\par}

\begin{wideillustration}{figure}
{\centering\includegraphics[width=0.78\textwidth]{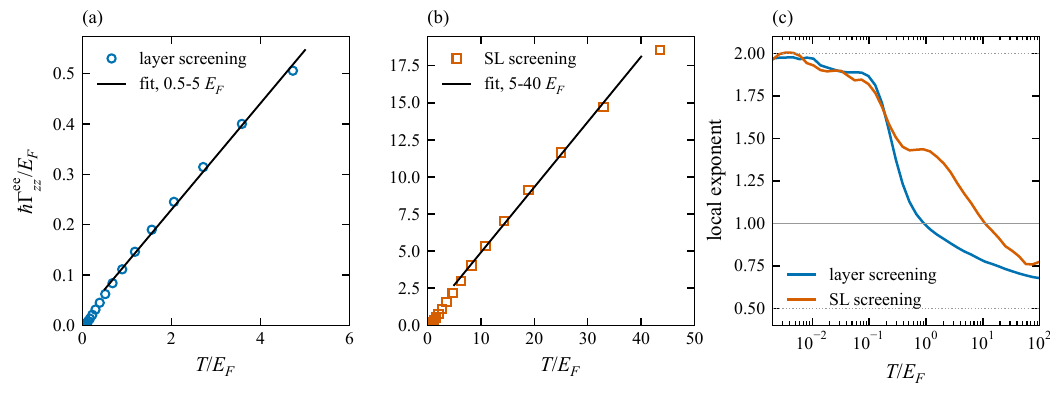}\par}
\caption{Near-linear crossover of Fig.~\ref{fig:eemain}
($\alpha=\sqrt2$, $k_Fd=1$, $t=0.01\EF$).
Panels (a) and (b) use linear axes and show straight-line fits over
$0.5\le T/\EF\le5$ for layer screening and $5\le T/\EF\le40$ for
superlattice screening, respectively. Panel (c) shows the local
exponent $\dd\ln\Gamma_{zz}^{\rm ee}/\dd\ln T$ on a logarithmic
temperature axis. The horizontal lines mark $2$, $1$, and $1/2$.}
\label{fig:eelin}
\par\medskip
{\centering\includegraphics[width=0.78\textwidth]{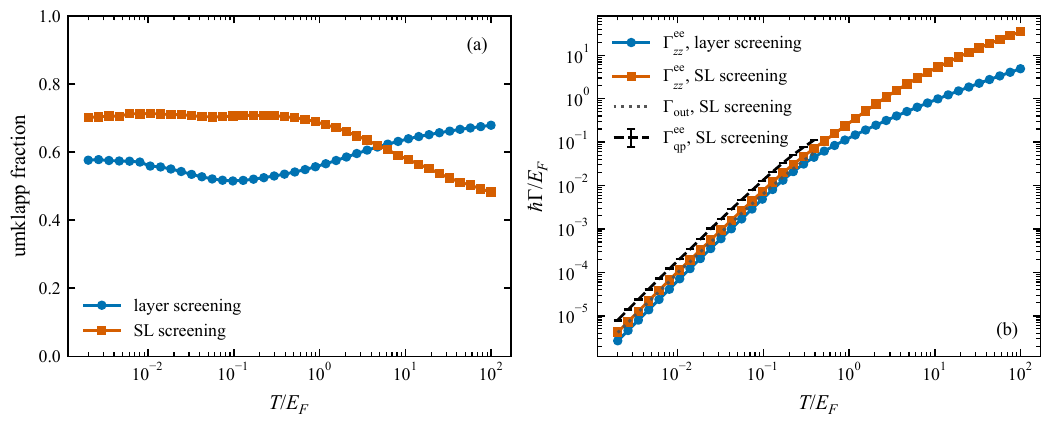}\par}
\caption{(a) Fraction of the collision functional for $\Phi=\sin\eta$ due to umklapp collisions ($\eta_{1}+\eta_{2}-\eta_{3}-\eta_{4}=\pm2\pi$, symmetric zone) versus $T$, for layer and superlattice screening. (b) Thermally averaged outgoing rate $\Gamma_{\rm out}$ and inverse lifetime $\Gamma_{\rm qp}^{\rm ee}$ (superlattice screening), compared with $\Gamma_{zz}^{\rm ee}=\sigma_0\rho_{zz}^{\rm ee}$ for both screening models. Error bars show Monte Carlo standard errors for $\Gamma_{\rm qp}^{\rm ee}$.}
\label{fig:eeumk}
\end{wideillustration}

\section{Collinear logarithms and their cutoffs}
\label{app:logcoeff}

\begin{table}[t]
\caption{Degenerate e-e coefficients. Analytic head-on slope $\mathcal C_{1}$ [Eqs.~\eqref{eq:C1parts}--\eqref{eq:C1SL}], the fitted slope $\mathcal C_{1}^{\rm fit}$ and intercept $\mathcal C_{0}^{\rm fit}$ of a linear fit of $(\EF/T^{2})\hbar\Gamma_{zz}^{\rm ee}$ versus $\ln(\EF/T)$ over $0.002\le T/\EF\le0.02$, for $t=0.001\EF$. The parallel logarithm is cut off in this window and contributes to the intercept, so these slopes are compared with $\mathcal C_1$, not $\mathcal C_1+\mathcal C_{\rm p}$.}
\label{tab:C1C0}
\begin{ruledtabular}
\begin{tabular}{llcccc}
screening & $r_{s}$ & $k_{F}d$ & $\mathcal C_{1}$ & $\mathcal C_{1}^{\rm fit}$ & $\mathcal C_{0}^{\rm fit}$\\
\hline
layer & 0.5 & 0.5 & 0.0165 & 0.0130 & 0.145 \\
layer & 0.5 & 1.0 & 0.0272 & 0.0212 & 0.261 \\
layer & 0.5 & 2.0 & 0.0344 & 0.0238 & 0.461 \\
layer & 1.0 & 0.5 & 0.0415 & 0.0362 & 0.221 \\
layer & 1.0 & 1.0 & 0.0684 & 0.0576 & 0.392 \\
layer & 1.0 & 2.0 & 0.0866 & 0.0690 & 0.664 \\
layer & 2.0 & 0.5 & 0.0830 & 0.0763 & 0.299 \\
layer & 2.0 & 1.0 & 0.1368 & 0.1205 & 0.526 \\
layer & 2.0 & 2.0 & 0.1732 & 0.1473 & 0.862 \\
SL & 0.5 & 0.5 & 0.0283 & 0.0290 & 0.178 \\
SL & 0.5 & 1.0 & 0.0565 & 0.0570 & 0.347 \\
SL & 0.5 & 2.0 & 0.1064 & 0.1076 & 0.586 \\
SL & 1.0 & 0.5 & 0.0652 & 0.0639 & 0.390 \\
SL & 1.0 & 1.0 & 0.1151 & 0.1120 & 0.689 \\
SL & 1.0 & 2.0 & 0.1803 & 0.1771 & 1.029 \\
SL & 2.0 & 0.5 & 0.1315 & 0.1256 & 0.748 \\
SL & 2.0 & 1.0 & 0.2020 & 0.1930 & 1.161 \\
SL & 2.0 & 2.0 & 0.2676 & 0.2583 & 1.527 \\

\end{tabular}
\end{ruledtabular}
\end{table}

In the flat-miniband calculation we set $\hbar=k_F=\EF=1$,
so $\varepsilon_i=k_i^2$ and
$\dd^2 k_i=\tfrac12\dd\varepsilon_i\dd\psi_i$.
At $T\ll\EF$ we can extend the energy integrals past the band
edge, giving
\begin{align}
&\int{\dd\varepsilon_1\dd\varepsilon_2\dd\varepsilon_3}\,
 f_1 f_2(1-f_3)(1-f_4)\nonumber\\
&\qquad=\int_{-\infty}^{\infty}
 \frac{\omega^2\,\dd\omega}{4\sinh^2(\omega/2T)}
 =\frac{2\pi^2}{3}T^3,
\end{align}
with $\omega=\varepsilon_3-\varepsilon_1$ and
$\varepsilon_4=\varepsilon_1+\varepsilon_2-\varepsilon_3$.
The remaining constraint
$\varepsilon_4=|\bm k_1+\bm k_2-\bm k_3|^2$ fixes $\psi_3$.
For the relative angle $\psi_{12}=\psi_1-\psi_2$
on the Fermi circle, $k_+=|\bm k_1+\bm k_2|
=2|\cos(\psi_{12}/2)|$. The angular Jacobian is
$[2k_+\sqrt{1-k_+^2/4}]^{-1}=1/(2|\sin\psi_{12}|)$
per root. Away from the collinear endpoints, the roots
approach $\bm k_3=\bm k_1$ and $\bm k_3=\bm k_2$.
Their sum gives
\begin{align}
I_{\rm 2D}&=\frac{T^3}{384\pi^3}\int_{-\pi}^{\pi}\dd\psi_{12}\,
\frac{\mathcal K(\psi_{12})}{2|\sin\psi_{12}|}+\ldots,\nonumber\\
\mathcal K(\psi_{12})&=4\big[U_2(q_{12})+U_2(0)
-U_1(0)U_1(q_{12})\big],
\end{align}
where $q_{12}=2|\sin(\psi_{12}/2)|$. The thermal
radial shifts cut off the head-on singularity at
$|\pi-|\psi_{12}||\sim T/\EF$ and the parallel singularity at
$|\psi_{12}|\sim T/\EF$. The two sides of each singularity give
$\ln(\EF/T)$ upon integrating $1/(2|\sin\psi_{12}|)$. The
head-on and parallel numerators are $\mathcal K_{\rm h}=\mathcal K(\pi)$
and $\mathcal K_{\rm p}=\mathcal K(0)$, respectively, so
\begin{equation}
I_{\rm 2D}[K]=\frac{T^3}{384\pi^3}
\left[(\mathcal K_{\rm h}+\mathcal K_{\rm p})\ln\frac{\EF}{T}+B\right]+o(T^3),
\label{eq:I2Dlog}
\end{equation}
where $B$ collects the nonlogarithmic contributions.
Equation~\eqref{eq:tau2D} with $g_0=1/(2\pi)$ gives
$\hbar\Gamma_{zz}^{\rm ee}=4\pi^2 I_{\rm 2D}/T$. Restoring
units yields Eq.~\eqref{eq:C1law}, with
$\mathcal C_1=(\pi/24)g_0^2\mathcal K_{\rm h}$ and
$\mathcal C_{\rm p}=(\pi/24)g_0^2\mathcal K_{\rm p}$.

To obtain the finite-$t$ cutoffs, set $u=|\bm k_1+\bm k_2|^2$,
$a_\pm=(k_1\pm k_2)^2$, and $b_\pm=(k_3\pm k_4)^2$, where
$k_i=|\bm k_i|$. The incoming and outgoing angular
Jacobians give a measure proportional to
\begin{equation}
\frac{\dd u}{\sqrt{(u-a_-)(a_+-u)(u-b_-)(b_+-u)}},
\end{equation}
on the intersection of the two intervals. The lower and
upper endpoints describe head-on and parallel collisions.
Using $k_i^2=E_i-w_i$ at energy conservation gives
\begin{equation}
a_+-b_+=2\Delta w-(a_--b_-),\qquad
\Delta w=w_3+w_4-w_1-w_2.
\end{equation}
For typical thermal and interlayer configurations the lower
endpoints differ by order $\max(T,t)^2$. At $t=0$ the upper
endpoints differ by order $T^2$, since energy conservation
cancels the linear energy shifts. At finite $t$ the
$\Delta w$ term gives an upper separation of order
$\max(T^2,t)$. Taking the square roots gives the angular
cutoffs $\max(T,t)$ and $\max(T,\sqrt t)$ in the reduced
units. Restoring $\EF$ gives Eq.~\eqref{eq:eelogs}.

An independent integration for $\chi=1$ and fixed
zero-temperature superlattice screening checks these
limits. At $r_s=k_Fd=1$ and $t=0$, the slopes between
$T/\EF=0.002$ and $0.004$ are $0.11486$ (head-on) and
$0.14610$ (parallel), compared with $0.11510$ and
$0.14615$ from the analytic coefficients. With the same $r_s$ and
$k_Fd$, varying $t$ at fixed $T/t=0.01$ gives a slope against
$\ln(\EF/t)$ of $0.18816$, compared with
$\mathcal C_1+\mathcal C_{\rm p}/2=0.18817$.

% Preserve the heading skip when REVTeX balances the columns.
\vspace*{4pt}
\section{Small-\texorpdfstring{$q$}{q} behavior for the bare interaction}
\label{app:bare}
In the flat-miniband limit, take $\Phi=\sin\eta$.
For $q\ll T$ (units as above) the dominant contribution
has $|\omega|\lesssim2q\ll T$, so that
$f(1-f(\cdot+\omega))\simeq-T\partial f/\partial\varepsilon$
and $\mathcal S(q,\omega)\simeq T/(8\pi^{2}q\sqrt{1-a^{2}})$,
$a=\omega/(2q)$, as long as $1-a^2\gg T$.
The collinear singularity is cut off at $1-a^2\sim T$, giving
\begin{equation}
\begin{aligned}
\mathcal F(q)&\equiv\int\dd\omega\,\mathcal S(q,\omega)
\mathcal S(q,-\omega)\\
&\simeq\frac{T^2}{32\pi^4 q}\left[\ln(4\EF/T)+O(1)\right].
\end{aligned}
\end{equation}
The deterministic quadrature gives
$\mathcal F(q)q/T^{2}=1.55\times10^{-3}$ at $T=0.1\EF$ and
$2.28\times10^{-3}$ at $T=0.01\EF$, in agreement with this
form (slope $1/(32\pi^{4})$ against $\ln(\EF/T)$).

With $4U_2(q)\simeq2(2\pi e^2/\kappa)^2d/q$ at $qd\ll1$,
the radial integrand $4U_2(q)\mathcal F(q)q/(2\pi)$ is
proportional to $1/q$ for $q\ll T$. For $q_{\min}\ll T\ll\min(1,1/d)$,
$I_{\rm 2D}\simeq(2\pi e^{2}/\kappa)^{2}d\,T^{2}
\ln(\EF/T)\ln(T/q_{\min})/(32\pi^{5})$. For
$T\ll q\ll\min(1,1/d)$, $\mathcal F(q)\simeq T^3/(96\pi^2q^2)$,
and the radial integrand scales as $T^3/q^2$.

Restoring physical units, for $q_{\min}\ll T/(\hbar v_F)\ll\min(k_F,1/d)$, the leading result is
\begin{equation}
\hbar\Gamma_{zz}^{\rm ee}\Big|_{\rm bare}\simeq\frac{\alpha^{2}k_{F}d}{2\pi}\;T\,\ln\frac{\EF}{T}\,\ln\frac{T}{\hbar v_{F}q_{\min}}.
\label{eq:bareT}
\end{equation}
For $T/(\hbar v_F)\ll q_{\min}\ll\min(k_F,1/d)$, the rate scales
as $T^2/q_{\min}$ [Fig.~\ref{fig:eebare}(b)]. The exchange term
remains finite in the small-$q$ region.

\begin{wideillustration}{figure}
\includegraphics[width=\textwidth]{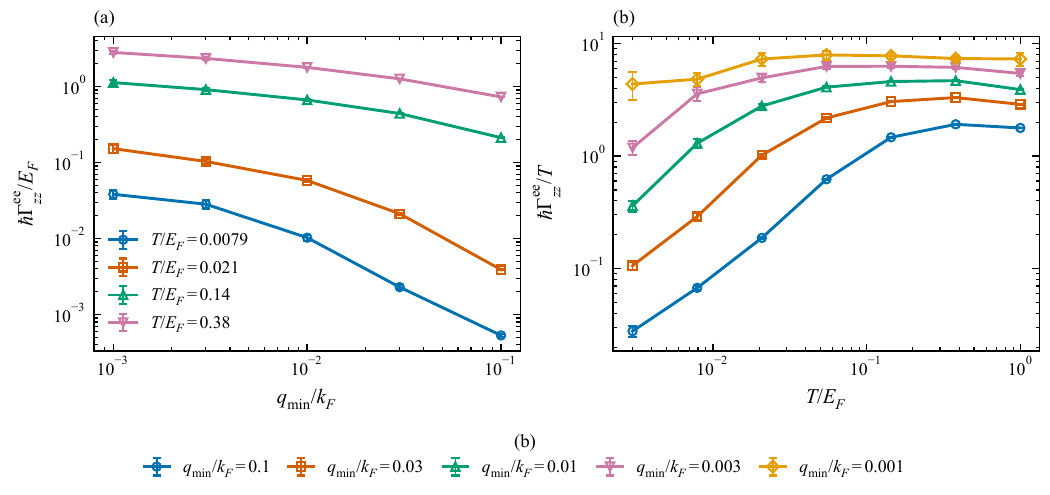}
\caption{Unscreened Coulomb interaction with an infrared cutoff $q_{\min}$ on the in-plane momentum transfer ($\alpha=\sqrt2$, $k_{F}d=1$, $t=10^{-3}\EF$, $\Phi=\sin\eta$). (a) $\hbar\Gamma_{zz}^{\rm ee}/\EF$ versus $q_{\min}/k_F$ at fixed $T$: logarithmic divergence as $q_{\min}\to0$. (b) $\hbar\Gamma_{zz}^{\rm ee}/T$ versus $T/\EF$ for several $q_{\min}/k_F$. In the degenerate regime, this ratio has only logarithmic temperature dependence for $\hbar v_{F}q_{\min}\ll T$ [Eq.~\eqref{eq:bareT}] and scales as $T/q_{\min}$ for $T\ll\hbar v_{F}q_{\min}$.
Monte Carlo errors from small-$q$ sampling are several percent.}
\label{fig:eebare}
\end{wideillustration}

\section{GaAs calibration and additional comparisons}
\label{app:gaas_details}

The dielectric-normalized piezoelectric coupling uses
$h_{14}=e_{14}/\varepsilon_0$, with $e_{14}=0.14$~C/m$^2$ in
Eq.~\eqref{eq:M}. The mobility calibration in Sec.~\ref{sec:gaas}
gives $\tau_{xx}^{\rm imp}(\EF{,0})=19$~ps and
$\tau_{zz}^{\rm imp}(\EF{,0})=21$~ps. The model has $r_s=1.13$,
$\alpha=1.60$, $k_Fd=0.98$, and $T_w=7.6$~K.

In the degenerate regime, using Eq.~\eqref{eq:lowTlog} and the
residual impurity resistivity gives
\begin{equation}
{\frac{\rho_{zz}^{\rm ee}}{\rho_{zz}^{\rm imp}(0)}
\simeq\frac{\tau_{zz}^{\rm imp}(\EF,0)}{\hbar}\,
\frac{T^2}{\EF}\big[\mathcal L(T,t)+\mathcal B(T,t)\big].}
\label{eq:eeimp}
\end{equation}
The leading ratio is independent of $t$ in the
flat-miniband degenerate regime and retains the cutoff
dependence of Eq.~\eqref{eq:eelogs} at lower temperatures.

At $10$ and $30$~K, the in-plane impurity resistivity changes by
$-1\%$ and $-10\%$ with fixed screening and by $8\%$ and $18\%$
with finite-$q$ screening [Fig.~\ref{fig:gaas}(c)]. At $10$~K,
$\Pi(2k_F,T)/g_0\simeq0.83$ and $\Pi(0,T)/g_0\simeq1$.
The ratio $\qTF/(2k_F)\simeq0.80$ gives moderate screening at
backscattering momenta. Above $4$~K the PE resistivity is about
one tenth of the DP resistivity. Both phonon curves bend toward
equipartition near $\TBG$ and $T_w$.

The residual resistivity ratio in Sec.~\ref{sec:gaas} is
$(\EF/t)^2(\tau_{xx}/\tau_{zz})/(k_Fd)^2$.
At $10$ and $30$~K, the interlayer impurity resistivity rises by $0.1\%$ and
$3.6\%$ with fixed screening and by $3.6\%$ and $18\%$ with
finite-$q$ screening. The e-e and impurity contributions cross at
$6.35$~K with fixed screening and $6.43$~K with finite-$q$ screening.

The e-e term is at least $50$ times the acoustic-phonon RTA term
from $1$ to $30$~K.

At the crossing with finite-$q$ screening, the e-e, impurity, and
phonon contributions to $\mathcal W/\kB$ are about $0.64$, $0.52$,
and $0.01$~K.

\clearpage
\bibliographystyle{apsrev4-2}
\interlinepenalty=10000\relax
\bibliography{sl_transport}
\end{document}